\documentclass[12pt,letterpaper]{article}
\usepackage[margin=1.25in,includefoot]{geometry}
\usepackage{setspace}
\usepackage{etoolbox}
\usepackage[T1]{fontenc}
\usepackage{lmodern,microtype}
\usepackage{amsmath,amssymb,amsthm,mathtools}
\usepackage{booktabs,array,tabularx,longtable}
\usepackage[labelsep=period]{caption}
\usepackage{enumitem,needspace,placeins}
\usepackage[round,authoryear]{natbib}
\setcitestyle{citesep={,}}
\usepackage{xcolor,xurl}
\usepackage{tikz}
\usetikzlibrary{patterns,decorations.pathreplacing}
\usepackage[colorlinks=true,linkcolor=blue!35!black,citecolor=blue!35!black,urlcolor=blue!35!black]{hyperref}
\makeatletter
\renewcommand\section{\@startsection{section}{1}{\z@}%
  {-2.5ex \@plus -1ex \@minus -.2ex}%
  {1.5ex \@plus .2ex}{\normalfont\Large\bfseries}}
\renewcommand\subsection{\@startsection{subsection}{2}{\z@}%
  {-2ex \@plus -.5ex \@minus -.2ex}%
  {1ex \@plus .2ex}{\normalfont\large\bfseries}}
\renewcommand\paragraph{\@startsection{paragraph}{4}{\z@}%
  {1.5ex \@plus .5ex \@minus .2ex}%
  {-1em}{\normalfont\normalsize\bfseries}}
\makeatother
\AtBeginDocument{%
  \setlength{\abovedisplayskip}{3pt plus 2pt minus 1pt}%
  \setlength{\belowdisplayskip}{3pt plus 2pt minus 1pt}%
  \setlength{\abovedisplayshortskip}{0pt plus 2pt}%
  \setlength{\belowdisplayshortskip}{3pt plus 2pt minus 1pt}%
}
\AtBeginEnvironment{abstract}{\onehalfspacing}
\AtBeginEnvironment{thebibliography}{\onehalfspacing\sloppy}
\AtBeginEnvironment{table}{\onehalfspacing}
\newtheorem{theorem}{Theorem}

\newtheorem{lemma}[theorem]{Lemma}
\newtheorem{corollary}[theorem]{Corollary}
\newtheorem*{proposition*}{Proposition}
\newtheorem*{theorem*}{Theorem}
\newtheorem*{lemma*}{Lemma}
\theoremstyle{definition}

\newtheorem{assumption}{Assumption}
\theoremstyle{remark}

\newcommand{\E}{\mathbb E}
\newcommand{\R}{\mathbb R}
\newcommand{\one}{\mathbf 1}
\newcommand{\Mnat}{M^{\natural}}
\newcommand{\cI}{\mathcal I}
\newcommand{\cO}{\mathcal O}
\newcommand{\cR}{\mathcal R}
\newcolumntype{Y}{>{\raggedright\arraybackslash}X}

\title{Understanding Pandora's Rule\\\large Why It Works and When It Works}
\author{Michael Choi\thanks{Email: michael.yfchoi@uci.edu. \\I thank Eeva Mauring and participants of UCI Macro Brownbag for comments.}\\University of California, Irvine}
\date{November 2026 }
\hypersetup{
  pdftitle={Understanding Pandora's Rule. Why It Works and When It Works},
  pdfauthor={Michael Choi},
  pdfsubject={Costly search with interacting discoveries},
  pdfkeywords={Pandora's rule, reservation price, costly information, gross substitutes, indexability, pairwise regret, effective values}
}

\providecommand{\PandoraNoContents}{}

\begin{document}
\maketitle
\vspace{-2.5em}
\begin{abstract}
We study when simple indices can solve complicated ordered search problems. We introduce a pairwise regret comparison method that explains Pandora's rule through the value of keeping later inspections optional. For bundle search, gross substitutes is necessary for a uniformly optimal index rule. Our rule ranks options by the gap between their reservation price and the value needed to improve the available bundle. Uniform optimality of this rule requires selection payoffs to equal the sum of selected values less a fixed bundle cost. Under this payoff, gross substitutes also guarantees optimality of our rule. Search priorities can reverse without changes in beliefs about unopened options. We extend the rule to a model combining bundle selection with overlapping inspection benefits or increasing net inspection costs. Finally, we derive static bundle demand from optimal search. Under deterministic cost growth, prices can change inspection order and hence the effective product quality entering demand.
\end{abstract}
\clearpage
% Define \PandoraNoContents when building the main reading copy.
\ifdefined\PandoraNoContents\else
\setcounter{tocdepth}{1}
\tableofcontents
\clearpage
\fi
\section{Introduction}
\label{sec:introduction}
In many sequential-search settings, agents use available information to decide which option to inspect next. Because costly search may stop before all options are inspected, these decisions can affect what is ultimately selected. In consumer markets, they shape which firms consumers encounter and can therefore influence market power and pricing. Yet finding the optimal inspection order generally requires comparing many contingent search paths. In \citet{Weitzman1979}'s classical Pandora problem, each uninspected option has a reservation price that summarizes its prize distribution and inspection cost. The searcher inspects the option with the highest reservation price and stops when the best prize in hand is at least as high as every remaining reservation price. We study why such one-dimensional search indices work, what economic restrictions make them possible, and when they generate tractable static demand systems for pricing analysis.

An entrepreneur assembling a production system may need several
machines of different types. Finding a suitable machine reduces the
appeal of close substitutes but preserves the need for machines that
perform other roles. As search proceeds, the net cost of evaluating
related machines may rise, with increases depending on which options
have been inspected and what they revealed. A discovery can therefore reverse the optimal order of the remaining inspections even though beliefs about their values have not changed. When can one score per option continue to guide search in such an environment?  %One source of rising net costs is knowledge accumulation: an evaluation can reveal a reusable technique, leaving less to gain from evaluations that might reveal it again.

We make three contributions.
First, we develop a regret-comparison method for choosing what to inspect next. \emph{Pairwise regret} is the loss from forcing a second inspection rather than preserving the option to leave it unopened. Comparing this loss in the two possible orders identifies the better first inspection. In Pandora’s problem, the two regrets have the same underlying kernel, so the option with the higher reservation price goes first. The same argument yields a symmetric-kernel test for proposed index rules in broader ordered-search environments.%\footnote{Regret comparisons also yield ordering results in particular models with discounted or correlated payoffs during search. These applications lie outside the environment characterized below and are not developed here.}

Second, we study bundle search, where several inspected options can be selected together. In our benchmark, selection payoff equals the sum of selected values less a cost that depends on the bundle but not on realized values. Inspections can also yield direct payoffs retained when an option is rejected. After taking inspections whose expected direct payoffs cover their costs, our rule compares each remaining option's reservation price with its \emph{replacement threshold}: the value needed to improve the best bundle already available. It inspects the option with the largest positive gap and stops when no positive gap remains.

We show that the gross substitutes (GS) condition of \citet{KelsoCrawford1982} is necessary for an index rule to remain optimal across inspection costs, independent report distributions, and menus. If GS fails, the preferred first inspection can depend on which other unopened options are available. Within the fixed bundle-cost class, GS of the negative bundle cost is also sufficient. We also show that uniform optimality of this particular index form forces the fixed bundle-cost selection payoff. Outside this form, GS of every realized payoff need not be sufficient.

The rule also applies when search starts with some products already inspected. Further search can improve the available bundle by replacing familiar products or adding new ones. It is enough that optimizing over the familiar products leaves GS over the new products. Familiar and new products may therefore be complements even though the remaining search problem admits an index rule.

We then extend the rule to combine bundle selection with overlapping inspection benefits. A discovery can reduce the benefits of later inspections and hence raise their net costs. Within families of related options, we impose sufficient restrictions on shared benefits, selection roles, and report distributions. These restrictions allow the rule to handle competition both in bundle selection and in the gains from inspection. Within this structured class, GS again characterizes uniform indexability.

At each step, the extended rule inspects options with nonpositive net costs first. Discoveries can lower reservation prices by reducing shared benefits, while a high selection value can raise substitutes' replacement thresholds. Thus, even a rejected option can redirect search, and a successful option can shift search to another family without ending it, although beliefs about unopened values do not change.

Third, we provide a search-theoretic foundation for static bundle demand, building on \citet{KleinbergWaggonerWeyl2016}, \citet{Armstrong2017}, and \citet{ChoiDaiKim2018}. Without overlapping inspection benefits, an option's \emph{effective value} is the smaller of its selection value and its reservation price. The bundle selected by the index rule maximizes total effective value less bundle cost. When the maximizer is unique, integrating over these values gives purchase probabilities without tracing the realized search path. Expected payoff is the expected static maximum plus any surplus from direct inspection payoffs.

With overlapping inspection benefits, the static calculation requires each family's prospective inspection order and reservation prices for each draw of discoveries. When increasing inspection costs follow a deterministic schedule common within each family, an ordering restriction on value distributions lets us compute the order and position-specific reservation prices before search. This case permits different prices and quality shifts within a family and yields an optimal index rule and a static demand representation from any starting history.

Prices can then affect demand through search order as well as direct utility. A price change can alter a product's inspection position and hence its effective quality. Purchase probabilities can jump when the within-family order reverses. The resulting demand system behaves as if product quality depended on prices, providing a basis for studying market power and pricing when consumers choose bundles and face increasing inspection costs.

\paragraph{Related work.}
\citet{OlszewskiWeber2015} ask which preferences support Pandora's
rule when inspections yield benefits even from rejected options.
They characterize these preferences when payoffs treat option
identities symmetrically. In this class, expected exploration returns
offset inspection costs. We pursue the same preference question
while allowing bundle costs to depend on which options are selected.
We also derive restrictions needed for any index rule, not just a
particular reservation-price formula. For restricted distributions,
their sufficient conditions keep reservation-price rankings unchanged
during search. Our discoveries can reverse these rankings without
changing beliefs about unopened options.

\cite{KleinbergWaggonerWeyl2016,Armstrong2017} and \cite{ChoiDaiKim2018} show that the standard Pandora's box problem can be represented as a static discrete-choice problem. \citet{Singla2018} extends this reformulation to combinatorial choice by converting greedy algorithms for static bundle-choice problems into search policies. Combined with greedy optimality under GS \citep{PaesLeme2017}, his construction yields an optimal search policy for pure bundle search without direct inspection payoffs (see footnote~\ref{fn:Singla}). His policy is not formulated as an index rule in our sense and can prescribe different inspection orders.
\citet{GuptaJiangScullySingla2019} and \citet{ChawlaChristouHarlevScully2026}  extend this approach to inspections performed in several stages. Our approach yields optimal index rules even when no
history-independent effective-value representation exists.

Increasing search costs have been studied through rising costs of
successive searches \citep{Stiglitz1987}, convex costs of accumulated
search time \citep{EllisonWolitzky2012}, and consumer fatigue
\citep{UrsuZhangHonka2023}. We give an explicit optimal index rule for
bundle search with a structured form of increasing net inspection
costs. Costs can respond to the identities and reports of 
inspected options within nested groups.

Pandora's rule and its static reformulation using effective values have supported various applications including price competition \citep{ChoiDaiKim2018}, structural demand
estimation in a BLP framework
\citep{MoragaGonzalezSandorWildenbeest2023}, and competitive information
provision \citep{AuWhitmeyer2023}. %Search-order data also provide information about preferences and their heterogeneity \citep{UrsuSeilerHonka2025}; see \citet{HonkaSeilerUrsu2024} for a broader discussion of pre-purchase data. 
Our generalized index rules and effective-value
representations provide tools for extending these lines of research
to bundle choice and increasing inspection costs.
For instance, these results provide a foundation for introducing
costly ordered search into bundle-demand estimation
\citep{Fan2013} and pricing with substitutable products
\citep{Armstrong2013,Bhargava2023}. The representation with increasing inspection costs provides a search-theoretic foundation for price-dependent effective product valuations, complementing models
in which prices affect the valuation of quality through salience
\citep{BordaloGennaioliShleifer2013} or reference-price effects
\citep{Pennesi2025}.

%\citet{Fan2013} allows households to choose at most two newspapers, with a utility penalty for the second. A nonnegative penalty gives a GS bundle cost, so this demand structure admits a search interpretation with product utilities net of the outside option read as effective values. See also \citet{Gentzkow2007} on bundle demand and \citet{BaiFeldmanSegevTopalogluWagner2024,CostaBerbegliaContardoCordeau2026} on multiple-purchase choice.

Other departures from Pandora allow selection without inspection
\citep{Doval2018}. \citet{FershtmanPavan2021},
\citet{Greminger2022}, and \citet{Zhang2026} study search
in which exploration opens further opportunities, connecting
their models to the branching-bandit framework of
\citet{KellerOldale2003}.
\citet{EliazFershtmanFrug2024} obtain index rules for scheduling
complementary activities.
Related work studies learning during search
\citep{Adam2001,KeVillasBoas2019} and approximation algorithms
for Pandora problems
\citep{BeyhaghiKleinberg2019,ChawlaGergatsouliTengTzamosZhang2020}.
%Regret compares first inspections directly, complementing bandit approaches to inspection order \citep{GittinsJones1974,Whittle1980,Weber1992,BertsimasNinoMora1996}.

Section~\ref{sec:regret-candidate} gives the regret proof of
Pandora's rule. Section~\ref{sec:environment} defines the
search environment, develops regret comparison, and applies it to
overlapping inspection benefits. Section~\ref{sec:bundle-search}
studies bundle search and characterizes the selection payoff that
supports the index rule. Section~\ref{sec:canonical-class} combines
bundle selection with overlapping inspection benefits and the resulting
increasing net inspection costs.
Section~\ref{sec:effective-values} studies the static reformulation
and its limits. Readers interested primarily in bundle-demand
applications may proceed from Section~\ref{sec:bundle-search} directly
to Sections~\ref{sec:scalar-choice-main} and
\ref{sec:deterministic-costs}. These results do not require the
overlapping-report conditions. Section~\ref{sec:literature-conclusion}
concludes.

\section{Why Pandora's rule works}
\label{sec:regret-candidate}

\subsection{Pandora's problem}
\label{sec:pandora-classical}

We begin with the undiscounted Pandora problem before we introduce the general search environment. 
There are finitely many unopened options. Option $i$ has an independent
real-valued prize $S_i$, with $\E|S_i|<\infty$, and costs $c_i >  0 $
to inspect. The searcher may inspect in any order, with recall and no
discounting, and eventually keeps the best observed prize or zero.
Write $\tau\geq0$ for the best payoff already available. The reservation price, or Weitzman index, $z_i\in\R$ solves
\begin{equation} \label{Weitzman_reservation_price}
 c_i=\E(S_i-z_i)^+.
\end{equation}

\citet{Weitzman1979} shows the following result:
\begin{theorem*}[Pandora's rule]
Inspect an unopened option with the highest reservation price if 
that price exceeds $\tau$. Stop when every remaining reservation price
is at most $\tau$.
\end{theorem*}

We now prove this classic result using the regret-comparison method.

\paragraph{Pairwise regret.}
Let $V_i$ be the expected payoff from inspecting $i$ first and then
continuing optimally, including its cost. Let $V_{ij}$ be the payoff
when $i$ and then $j$ must be the first two inspections, followed by optimal
continuation. Define $r_{i\mid j}=V_j-V_{ji}$ as the loss from
requiring $i$ next after $j$, rather than leaving it optional.
Both forced orders reveal the same two prizes at the same total cost,
so $V_{ij}=V_{ji}$ and
\[
 V_i-V_j=r_{j\mid i}-r_{i\mid j}.
\]
Thus a larger regret from requiring $i$ after $j$ favors inspecting
$j$ first, since starting with $j$ preserves the more valuable option
of leaving $i$ unopened.

Write $V_j(c,c_j)$ for the first-inspection value when $i$ costs
$c$, holding all other inputs fixed. Free inspection is harmless, so $V_{ji} = V_j(0,c_j) - c_i$. Therefore, 
\[
 r_{i\mid j}(c)=V_j(c,c_j)-V_j(0,c_j)+c.
\]
Let $\sigma_{i\mid j}(c)$ be the probability of eventually
inspecting $i$ under optimal continuation, given that $j$ is already inspected.
The envelope theorem then gives $\partial_c V_j(c,c_j)=-\sigma_{i\mid j}(c)$
almost everywhere. Hence
\begin{equation}
 r_{i\mid j}(c_i)=\int_0^{c_i}[1-\sigma_{i\mid j}(c)]\,dc.
 \label{eq:classical-cost-envelope}
\end{equation}
Appendix~\ref{app:regret-envelopes} gives the details of the envelope argument.

\begin{proof}[Proof of Pandora's rule]
Induct on the number of unopened options. Let $i$ have a highest
reservation price $z_i>\tau$.  Let $\bar F_\ell(t)=\Pr(S_\ell>t)$.

In (\ref{eq:classical-cost-envelope}), if $i$'s cost is some $c<c_i$, then its reservation price is some $t>z_i$, so it remains the leader. By induction, after some rival $j$ is inspected, $i$ is inspected next if $S_j<t$, while search stops
otherwise. Thus $1-\sigma_{i\mid j}(c)=\bar F_j(t)$. By \eqref{Weitzman_reservation_price}, $c=\E(S_i-t)^+$,
so $dc=-\bar F_i(t)\,dt$. Changing variables in
\eqref{eq:classical-cost-envelope} gives
\begin{equation}
 r_{i\mid j}
 =\int_{z_i}^{\infty}\bar F_i(t)\bar F_j(t)dt.
 \label{eq:classical-regret-comparison1}
\end{equation}

Next, suppose $i$ is inspected first, reduce $j$'s cost and write $t$ for its
reservation price. The event $S_i\geq t$ leaves $j$ unopened. Other options with reservation prices above $t$ may
be inspected first and reveal prizes that also leave $j$ unopened. Hence $j$'s omission
chance is at least $\bar F_i(t)$. The same change of variables, now with $dc=-\bar F_j(t)\,dt$, gives
\begin{equation}
r_{j\mid i}
 \geq\int_{z_j}^{\infty}\bar F_j(t) \bar F_i(t) dt.
 \label{eq:classical-regret-comparison2}
\end{equation}
Since $z_i\geq z_j$, $r_{i|j} \leq r_{j|i}$ by \eqref{eq:classical-regret-comparison1} and \eqref{eq:classical-regret-comparison2}. This inequality implies $V_i\geq V_j$ for every rival by the regret identity. Inspecting $i$ also beats stopping, since $z_i>\tau$.

If all reservation prices are at most $\tau$, inspecting any one option cannot generate positive expected surplus, and it remains so as the best prize in hand rises. Summing these surpluses along any inspection policy shows that stopping is optimal.
\end{proof}

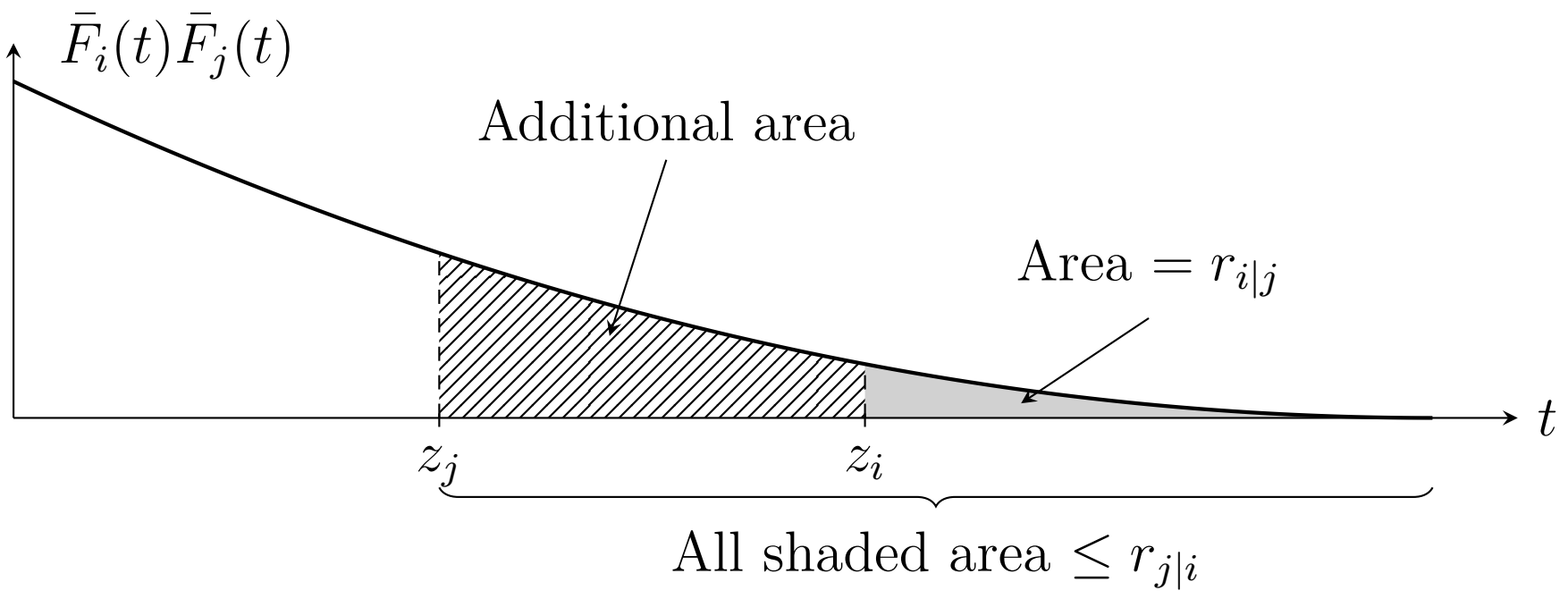
\begin{figure}[htbp]
\centering
\begin{tikzpicture}[x=1.05cm,y=0.83cm,>=stealth,
                    every node/.style={font=\fontsize{12}{14}\selectfont}]
  \fill[black!18] (6,0)
      -- plot[domain=6:10,samples=90] (\x,{3*(1-\x/10)^2}) -- (10,0) -- cycle;
  \path[pattern=north east lines] (3,0)
      -- plot[domain=3:6,samples=70] (\x,{3*(1-\x/10)^2}) -- (6,0) -- cycle;
  \draw[thick] plot[domain=0:10,samples=150] (\x,{3*(1-\x/10)^2});
  \draw[->] (0,0) -- (10.6,0) node[right] {$t$};
  \draw[->] (0,0) -- (0,3.34);
  \node[anchor=west] at (0.18,3.32) {$\bar F_i(t)\bar F_j(t)$};
  \draw[dashed] (3,0) -- (3,{3*(1-3/10)^2});
  \draw[dashed] (6,0) -- (6,{3*(1-6/10)^2});
  \draw (3,0.04) -- (3,-0.08) node[below] {$z_j$};
  \draw (6,0.04) -- (6,-0.08) node[below] {$z_i$};
  \node[align=center] (extra) at (4.6,2.65) {Additional area};
  \draw[->] (extra.south) -- (4.2,0.73);
  \node[align=center] (leader) at (8,1.32) {Area $=r_{i\mid j}$};
  \draw[->] (leader.south) -- (7.1,0.13);
  \draw[decorate,decoration={brace,mirror,amplitude=4pt}]
        (3,-0.62) -- (10,-0.62);
  \node[anchor=north,align=center] at (6.5,-0.84)
        {All shaded area $\leq r_{j\mid i}$};
\end{tikzpicture}
\caption{Pairwise regret when $i$ has a highest reservation price and
$z_i>\tau$. The solid region equals $r_{i\mid j}$. The full shaded
region equals $\E(\min\{S_i,S_j\}-z_j)^+$, a lower bound on
$r_{j\mid i}$. The bound is exact with only two unopened options and
$z_j>\tau$.}
\label{fig:regret-areas}
\end{figure}

Both integrals have the same integrand, since reversing the order
swaps the two tail factors. The higher reservation price gives
the shorter regret integral. Another way to interpret the integral is to observe that  
\[
 \int_z^\infty\bar F_i(t)\bar F_j(t)\,dt
 =\E\bigl(\min\{S_i,S_j\}-z\bigr)^+.
\]
Thus both integrals in \eqref{eq:classical-regret-comparison1} and \eqref{eq:classical-regret-comparison2}
are expected excesses of the same smaller prize, $\min\{S_i,S_j\}$.  
Figure~\ref{fig:regret-areas} displays these expected excesses as areas
under the tail probability of the smaller prize.

\citet{Weitzman1979} proves the rule by an interchange argument.
If a policy inspects two options in the wrong index order, swapping
those inspections while leaving the rest of the policy unchanged
weakly raises expected payoff. \citet{OlszewskiWeber2015} give a
shorter proof using the Gittins index theorem. Effective-value proofs
instead show that Pandora's rule attains a static upper bound on every
search policy's expected payoff
\citep{KleinbergWaggonerWeyl2016,Armstrong2017}.
Our regret proof compares first inspections through the value of
leaving the other option optional.
Equations~\eqref{eq:classical-regret-comparison1} and \eqref{eq:classical-regret-comparison2}  show directly why
the higher reservation price goes first.

\subsection{Selecting several options}
\label{sec:capacity-search}

Suppose the searcher can select up to $K\geq1$ inspected options
and receives the sum of their values. All other assumptions are unchanged.
Write $h$ for the inspected options and their values. Let $\tau$ be zero
if fewer than $K$ inspected options have positive values, and otherwise
the $K$th-highest inspected value. The optimal rule again inspects an
option with the highest reservation price and stops when that price
does not exceed $\tau$.

\begin{proof}
Use the same induction and notation as in the preceding proof. Let $i$ have a highest
reservation price $z_i>\tau$, and let $\mathcal G_h(t)$ be the event that
at least $K-1$ inspected values exceed $t$.
When $i$'s cost is lowered so that its reservation price becomes
$t\geq z_i$, it remains the leader. By induction, for almost every $t$, inspecting $j$ leaves $i$ unopened exactly when $\mathcal G_h(t)$
holds and $S_j>t$.
Conversely, when $j$'s reservation price is $t\geq z_j$,
$\mathcal G_h(t)$ and $S_i>t$ suffice to leave $j$ unopened
after inspecting $i$, since further inspections can only
raise the common threshold. Therefore, the pairwise regrets satisfy
\[
\begin{aligned}
r_{i\mid j}
&=\int_{z_i}^{\infty}\one_{\mathcal G_h(t)}
  \bar F_i(t)\bar F_j(t)\,dt\\
&\leq\int_{z_j}^{\infty}\one_{\mathcal G_h(t)}
  \bar F_i(t)\bar F_j(t)\,dt
\leq r_{j\mid i}.
\end{aligned}
\]
The added indicator, $\one_{\mathcal G_h(t)}$, is symmetric in $i,j$, so the regret identity
and the unchanged stopping argument complete the induction.
\end{proof}

\section{Ordered search and regret comparison}
\label{sec:environment}

The preceding proofs compare first inspections through the value of
leaving the other inspection optional. In both cases, the regret
comparison has a kernel that is symmetric in the two options.
We now formulate the corresponding \emph{symmetric-kernel test}
for proposed index rules in a general ordered-search environment.

\subsection{Search and stopping}
\label{sec:physical-environment}

Let $\cO$ be a finite set of options. A history $h$ records which
options have been inspected, in what order, what they reported,
and what costs were paid, together with all other public information.
Write $\cI(h)$ for the inspected options and
$\cR(h)\subseteq\cO\setminus \cI(h)$ for the remaining unopened options currently
available.

The searcher may inspect the available options in any order and stop
at any stage. Inspecting $i\in \cR(h)$ costs $c_i\geq0$, reveals a report
$Y_i$, and removes only $i$ from the menu. Write $h\oplus(i,y)$ for the history after
inspecting $i$, observing report $y$, and paying its cost. Write
$h_i=h\oplus(i,Y_i)$ for the random successor history. There is recall
and no discounting. A \emph{submenu} removes unopened options without
revealing their reports or changing the distributions or costs of the
options that remain.

At stopping, the searcher chooses a feasible terminal action. Let
$U(h)\in\R$ be the maximum stopping payoff, which is assumed to be
known and attained. An outside option with known payoff is always
available without inspection. Normalize the best stopping payoff
before any inspection to zero. A fixed technology specifies what inspections can reveal, how
information is updated, which terminal actions are feasible, and their
payoffs.   The searcher maximizes the expected terminal
payoff less inspection costs.

We evaluate the search problem at \emph{admitted histories}: histories
that can be reached from the initial history by inspecting available
options one at a time, with each report compatible with some
distribution profile in the full class of report distributions, defined below. An admitted history need not be
reached by the proposed rule or have positive chance under the
distribution profile being considered.
Unless otherwise stated, the \emph{full class of report distributions} contains every
distribution consistent with the reporting technology, including  deterministic report profiles.

\paragraph{Order, free inspection and stopping.}
\label{sec:regret-environment}
All index results maintain Assumption \ref{ass:order-invariance}. The other conditions are
used only when stated. Technical details are in
Appendix~\ref{sec:regret-regularity}.

\begin{assumption}[Order invariance]
\label{ass:order-invariance}
At every admitted history $h$, inspecting a set
$A\subseteq \cR(h)$ in different orders gives the same joint
distribution of the named reports. Conditional on those reports,
the remaining inspections, feasible terminal actions, and their
payoffs are also the same. Only the chronological record may differ.
\end{assumption}

\Needspace{7\baselineskip}
\begin{assumption}[Harmless free inspection]
\label{ass:harmless-free-inspection}
Let $V(h,\cR;c)$ be the optimal continuation value, net of future
inspection costs, and let $V_i(h,\cR;c)$ be the value from inspecting
$i$ next and then continuing optimally, including the cost $c_i$.
At every admitted
history, for all cost vectors $c\geq0$ and every
$i\in \cR(h)$,
\[
 c_i=0\quad\Longrightarrow\quad V_i(h,\cR;c)=V(h,\cR;c).
\]
Thus forcing any free available inspection next does not reduce value.
\end{assumption}

Under order invariance, a free inspection is harmless when it preserves
the terminal actions and payoffs available before the inspection.
Discounting or imperfect recall can potentially make an inspection harmful even when its inspection cost is zero.

\begin{assumption}[Declining one-inspection gains]
\label{sec:environment-depletion}
Define the one-inspection gains by
\[
 \mu_i(h)=\E_h[U(h_i)-U(h)],
\]
which is the gross gain from inspecting $i$ and then stopping optimally.
Assume that every report weakly reduces the
 gain from each remaining option:
\begin{equation*}
 \mu_j\bigl(h\oplus(i,Y_i)\bigr)\leq\mu_j(h)
 \qquad\text{almost surely}.
\end{equation*}
\end{assumption}

Declining gains justify one-step look-ahead stopping. Suppose
$c_i\geq\mu_i(h)$ for every remaining option. Any later inspection
of $i$ also has nonpositive expected net gain, since one-inspection
gains decline. The change in stopping payoff is the sum of successive
one-inspection increments, so no policy improves on stopping.

\subsection{Index rules and uniform optimality}
\label{sec:uniform-comparisons}

An \emph{index rule} assigns an index to each unopened option
and to stopping. An option's index may depend on its own report
distribution and inspection cost, observed reports, and the
fixed technology. It may not depend on unopened rivals' distributions
or costs, or on which rivals remain available. Normalize the stopping
index to zero.
The rule chooses the action with the highest index, using one fixed
tie-break order. Indices may change as reports arrive.
Removing an unopened option does not change the inputs used to compute
the surviving options' indices.

Fix the permitted distribution profiles and admitted histories, while
holding preferences and technology fixed. A rule is
\emph{uniformly optimal} if it is optimal for every permitted
distribution profile, every finite nonnegative cost vector, every
submenu, and every admitted history, including histories the rule
itself never reaches.

%Unless otherwise stated, the \emph{full report family} contains every distribution consistent with the fixed reporting technology and its compatibility restrictions. At every admitted history and submenu, it also contains every compatible deterministic report profile. Direct inspection payoffs may have any integrable distribution and may be translated by a constant without changing the other report coordinates or any remaining inspection.

\subsection{Pairwise regret}
\label{sec:common-free-anchor}

Fix a history $h$, a menu, and two remaining options $i,j$. Call the
other options in the menu \emph{outsiders}. Maintain
Assumptions~\ref{ass:order-invariance}
and~\ref{ass:harmless-free-inspection}, holding all outsiders'
distributions and costs fixed. Write $V_i(c_i,c_j)$ for the value of
inspecting $i$ first and then continuing optimally, including its
inspection cost. Write $V_{ij}(c_i,c_j)$ for the value when $i$ and then $j$
must be the first two inspections, followed by optimal continuation.

Write $V_j(c,c_j)$ when $i$'s inspection cost is set to $c$ and
everything else remains unchanged. Harmless free inspection gives
$V_{ji}(c,c_j)=V_j(0,c_j)-c$. Define \emph{pairwise regret} by
\begin{equation}
 r_{i\mid j}(c)
 \equiv c-\bigl[V_j(0,c_j)-V_j(c,c_j)\bigr].
 \label{eq:pair-regret-refund}
\end{equation}
Thus, after $j$ has been inspected, regret measures the loss from
requiring $i$'s inspection rather than leaving it optional.

When both inspections are free,
Assumption~\ref{ass:harmless-free-inspection} allows both reports to
be obtained immediately without loss. Order invariance then gives the
same report distribution and continuation problem in either order.
Hence
$V_i(0,0)=V_j(0,0)$.
This common continuation value cancels when we compare first
inspections, leaving only the possibility of avoiding the other
inspection cost.

\Needspace{7\baselineskip}
\begin{lemma}[Pairwise regret]
\label{lem:common-free-pair}
Under Assumptions~\ref{ass:order-invariance}
and~\ref{ass:harmless-free-inspection},
\begin{equation}
 V_i(c_i,c_j)-V_j(c_i,c_j)
 =r_{j\mid i}(c_j)-r_{i\mid j}(c_i).
 \label{eq:pair-accounting}
\end{equation}
Each regret is nonnegative and nondecreasing in its inspection cost,
with any cost increase raising regret by at most the same amount.
\end{lemma}

\begin{proof}
Equality of the free-continuation values gives
\[
\begin{aligned}
V_i
=V_i(c_i,0)-c_j+r_{j\mid i}(c_j)
=V_j(0,0)-c_i-c_j+r_{j\mid i}(c_j),
\end{aligned}
\]
and analogously for $V_j$. Subtracting proves
\eqref{eq:pair-accounting}.

Increasing an unpaid inspection cost by $\delta\geq0$ reduces any
fixed policy's expected payoff by between $0$ and $\delta$. The same
bounds hold for the optimal continuation value. The definition of
regret therefore gives
\[
 0\leq r_{i\mid j}(c+\delta)-r_{i\mid j}(c)\leq\delta.
\]
Since $r_{i\mid j}(0)=0$, regret is nonnegative. This argument also
makes first-inspection values continuous in each cost.
\end{proof}

Equation~\eqref{eq:pair-accounting} extends the comparison used in
Section~\ref{sec:regret-candidate}. A larger $r_{i\mid j}$ makes it more
valuable to leave $i$ optional and therefore favors inspecting $j$
first. Pairwise regret comparisons identify a best first inspection,
since any maximizer $i$ of $V_i$ satisfies
$r_{i\mid j}(c_i)\leq r_{j\mid i}(c_j)$ for every rival $j$.
The next result turns this comparison into a test of a proposed
index rule.

\subsection{The symmetric-kernel test}
\label{sec:smooth-kernel}\label{sec:regret-balance}

We now abstract the comparison in Pandora's problem. Maintain
Assumptions~\ref{ass:order-invariance}--\ref{sec:environment-depletion}
and consider a proposed index. At positive costs, option $i$'s index is
positive for $c<\mu_i(h)$ and nonpositive for $c>\mu_i(h)$.
In the interval $c<\mu_i(h)$, it is strictly decreasing in $c$, possibly with
jumps. Appendix~\ref{sec:regret-cutoff-conventions} gives the zero-cost conventions.  

Define the \emph{cost cutoff} $C_i(h,u)$ at index level $u\geq0$
as the supremum of positive inspection costs at which $i$'s index
exceeds $u$, or zero if there are none. In the Pandora model,
subtracting the stopping payoff gives the index $z_i(c)-\tau(h)$.
Thus by \eqref{Weitzman_reservation_price},
$C_i(h,u)=\E(S_i-\tau(h)-u)^+$.

Let $\sigma_{i\mid j}(c')$ be the probability that an optimal
continuation eventually inspects $i$ after $j$, when $i$ costs $c'$.
By \eqref{eq:pair-regret-refund},
\begin{equation}
 r_{i\mid j}(c)=\int_0^c\bigl[1-\sigma_{i\mid j}(c')\bigr]dc',
 \label{eq:eventual-omission-envelope}
\end{equation}
since $\partial_c V_j(c,c_j)=-\sigma_{i\mid j}(c)$ almost everywhere.
For absolutely continuous cutoffs, changing variables gives
\begin{equation}
 r_{i\mid j}\bigl(C_i(h,u)\bigr)
 =\int_u^\infty\bigl[-\partial_t C_i(h,t)\bigr]
   \bigl[1-\sigma_{i\mid j}(C_i(h,t))\bigr]dt.
 \label{eq:regret-index-integral}
\end{equation}
The integrand multiplies the rate at which the cost cutoff falls
by the probability of eventual omission.
Appendix~\ref{app:regret-envelopes} gives the envelope argument.

\begin{theorem}[The symmetric-kernel test]
\label{thm:symmetric-kernel} 
Maintain Assumptions~\ref{ass:order-invariance}--\ref{sec:environment-depletion}
and the preceding index monotonicity and cutoff conventions.
Suppose the cost cutoffs are absolutely continuous.
The rule is uniformly optimal if and only if, for every history,
pair, and outsider configuration,
\[
 \bigl[-\partial_u C_i(h,u)\bigr]\bigl[1-\sigma_{i\mid j}(C_i(h,u))\bigr]
 =
 \bigl[-\partial_u C_j(h,u)\bigr]\bigl[1-\sigma_{j\mid i}(C_j(h,u))\bigr]
\]
for almost every positive index level $u$ above every outsider's index.

\end{theorem}

\begin{proof}
By \eqref{eq:regret-index-integral}, integrating the kernel
identity gives
\begin{equation}
 r_{i\mid j}\bigl(C_i(h,u)\bigr)
 =r_{j\mid i}\bigl(C_j(h,u)\bigr)
 \label{eq:regret-balance}
\end{equation}
for every positive index level $u$ above every outsider's index,
since the cutoffs and regrets tend to zero at the upper endpoint.
Conversely, differentiating this equality gives the kernel
identity almost everywhere.

For necessity, set $c_i=C_i(h,u)$ and $c_j=C_j(h,u)$. If $c_i>0$,
slightly lower $c_i$ and raise $c_j$. Option $i$ becomes the unique
leader, so uniform optimality makes it weakly better to inspect first.
Continuity in costs gives $V_i\geq V_j$ at the cutoffs. If $c_i=0$,
harmless free inspection gives this inequality directly. Reversing the
roles yields $V_i=V_j$, and Lemma~\ref{lem:common-free-pair} gives
\eqref{eq:regret-balance}.

For sufficiency, induct on the number of remaining options. If a
positive-cost option $i$ leads at a positive level $u$, then
$c_i=C_i(h,u)$ and $c_j\geq C_j(h,u)$ for every rival $j$.
Equation~\eqref{eq:regret-balance} and monotonicity give
\[
 r_{i\mid j}(c_i)
 =r_{j\mid i}\bigl(C_j(h,u)\bigr)
 \leq r_{j\mid i}(c_j).
\]
Lemma~\ref{lem:common-free-pair} makes $i$ weakly optimal among first
inspections. Its positive index implies a nonnegative one-inspection
net gain, so it also weakly beats stopping. If no index is positive,
declining one-inspection gains justify stopping. Harmlessness handles
free inspections. Cost limits give the same conclusions at ties and
one-sided boundaries.
\end{proof}

The test compares the two regret integrands. It can also be verified
by checking \eqref{eq:regret-balance} through direct payoff calculations.
The next example verifies the kernel identity.

\subsection{Example: Overlapping generalists and specialists}
\label{sec:laminar-overlap}
We now apply the symmetric-kernel test in an environment where the searcher collects valuable facts from potentially overlapping
sources. An inspection may reveal a fact already available from another
source. There are finitely many facts, with value $w_e>0$ for fact
$e$. Option $i$ can reveal facts in $E_i$. It reports fact $e\in E_i$
with probability $\alpha_i\lambda_e$ and reports nothing otherwise,
where
\[
\alpha_i,\lambda_e>0,
\qquad
\alpha_i\sum_{e\in E_i}\lambda_e\leq1.
\]
Reports are independent. At history $h$, stopping pays the
total value of the facts already known.

Assume that the groups of options capable of reporting each fact are
laminar, meaning any two  groups are either nested or disjoint.   Two options
may share one fact and differ in others. The fact sets $E_i$, reporting
rates $\alpha_i$, and inspection costs $c_i$ may differ across options.
Write $g_i(h)$ for the expected gain in overlapping inspection benefits from inspecting $i$.
The proposed index is
\begin{equation}
\frac{g_i(h)-c_i}{\alpha_i}
=\sum_{\substack{e\in E_i\\e\text{ not known at }h}}
 \lambda_ew_e
-\frac{c_i}{\alpha_i}.
\label{eq:laminar-fact-index}
\end{equation}

\begin{theorem*}[Fact-collection rule]
Inspect an option with the largest positive index \eqref{eq:laminar-fact-index}.
Stop when every remaining index is nonpositive.
\end{theorem*}

\begin{proof}
Induct on the number of remaining options, so that the rule is
optimal after the first inspection. We verify
Theorem~\ref{thm:symmetric-kernel} for the positive part of this index. Its cost cutoff is
\[
 C_i(h,u)=\bigl[g_i(h)-\alpha_i u\bigr]^+.
\]

Fix a common index level $t>0$ for $i,j$ above every other
option's index, and suppose both cost cutoffs are positive.
Compare $j$ first ($i$ deferred) with $i$ first ($j$ deferred),
using the same reports for all other options. Only a shared new
fact can cause omission as otherwise the deferred option retains
index $t$ and is inspected next.

Suppose the first inspection reports a shared new fact $e$.
The deferred option's index falls to $t-\lambda_e w_e$ in
either order. Every option capable of reporting $e$ loses the
same amount, so the deferred option remains ahead within that
group. Only options outside the group can be inspected before it.
By laminarity, their discoveries affect either the entire group
equally or none of it. After each intervening inspection, the
deferred option therefore remains ahead within the group and has
the same index in both orders. Options outside the group also
have the same indices in both orders. Thus, conditional on $e$,
the deferred option's omission probability is the same in both
orders for almost every~$t$, denote it by $p_e(t)$.

The forced options report $e$ with probabilities
$\alpha_j\lambda_e$ and $\alpha_i\lambda_e$, respectively.
Summing over shared facts not yet known at $h$ gives
\[
\begin{aligned}
 1-\sigma_{i\mid j}(C_i(h,t))
 &=\alpha_j\sum_e\lambda_e p_e(t),\\
 1-\sigma_{j\mid i}(C_j(h,t))
 &=\alpha_i\sum_e\lambda_e p_e(t).
\end{aligned}
\]
For positive cutoffs, $-\partial_t C_\ell(h,t)=\alpha_\ell$.
Theorem~\ref{thm:symmetric-kernel}'s symmetric-kernel condition  is 
\begin{equation} \label{eq:fact-matched-omission}
 \alpha_i\bigl[1-\sigma_{i\mid j}(C_i(h,t))\bigr]
 =\alpha_j\bigl[1-\sigma_{j\mid i}(C_j(h,t))\bigr].
\end{equation}
Both sides equal $\alpha_i\alpha_j\sum_e\lambda_e p_e(t)$,
so the condition holds.

If $g_i(h)/\alpha_i<t<g_j(h)/\alpha_j$, only $j$ has a positive
cost cutoff. For a fact available to $j$ but not $i$, laminarity places
its reporting group inside every group shared by $i,j$. Shared
discoveries lower all members of this group equally, so $j$ remains
ahead of its other reporters until inspection. Only shared facts can
therefore reduce $j$'s index beforehand. Their total normalized value
is at most $g_i(h)/\alpha_i<t$, so $j$'s index remains positive.
Since the menu is finite and the rule cannot stop with $j$ still
unopened, $j$ is eventually inspected. The reverse case is identical.

For $g_i(h)/\alpha_i<t<g_j(h)/\alpha_j$, the preceding
argument shows that $j$ is never omitted. Meanwhile, $C_i(h,t)$
is constant at zero on this interval, so its derivative is zero.
Hence both kernels vanish.  
The same holds with $i,j$ reversed. If both cutoffs are zero,
both cutoff derivatives vanish. Discoveries reduce marginal
benefits, so the stopping condition holds.
Theorem~\ref{thm:symmetric-kernel} completes the induction.
\end{proof}

Laminarity is used  when an option outside the shared fact's
reporting group intervenes. Without it, another reporting group could
cross this group, so a later discovery could move the deferred option
differently in the two orders and leave it unopened with different
probabilities.

A discovery can change the inspection order. The symmetry that explains Pandora's fixed ordering therefore also explains an index rule whose
ordering changes as benefits accumulate. This example isolates displacement
in future inspection opportunities: discoveries can change the value and order
of later inspections even without competition in terminal selection. The next
section isolates the complementary force---displacement in the selected
bundle. Section~\ref{sec:canonical-class} then combines the two forces.

\section{Bundle search}
\label{sec:bundle-search}

We first show that gross substitutes is necessary for any uniformly optimal index rule. We then specialize to pure bundle search, where the selection payoff is the sum of selected values less a fixed bundle cost. Within this preference class, gross substitutes is necessary and sufficient for indexability. We also show that uniform optimality of our search rule requires the selection payoff to have this pure-bundle form. Finally, we extend the pure-bundle result to search that begins with several products already inspected. After optimizing over these familiar products, the same rule applies whenever the residual bundle cost over the remaining products satisfies gross substitutes.

\subsection{Substitution and indexability}
\label{sec:weighted-ranks}
We make precise in what sense substitution is necessary for indexability. The relevant restriction is gross substitutes (GS), which limits how options displace one another in the terminal choice.

\paragraph{Gross substitutes is necessary.}
A valuation over bundles $v:2^{\cO}\to\R$ satisfies
\emph{gross substitutes} on $\cO$ \citep{KelsoCrawford1982} if, for every pair of
price vectors $p,p'\in\R^{\cO}$ with $p'\ge p$
and every
\[
A\in\arg\max_{B\subseteq\cO}
\left\{v(B)-\sum_{i\in B}p_i\right\},
\]
there exists
\[
A'\in\arg\max_{B\subseteq\cO}
\left\{v(B)-\sum_{i\in B}p'_i\right\}
\]
such that $\{i\in A:p'_i=p_i\}\subseteq A'.$
Thus, raising some prices never requires dropping an
initially optimal option whose price is unchanged.
In the deterministic search problems below, inspection costs play the
role of these prices.

For a finite-valued valuation on $2^{\cO}$, GS is equivalent to
$\Mnat$-concavity \citep{FujishigeYang2003}.
This property is characterized by submodularity---an option's marginal
value weakly decreases as the bundle expands---and the local exchange
condition \eqref{eq:gs-local-exchange} in
Appendix~\ref{app:deterministic-gs}
\citep{ReijnierseVanGellekomPotters2002,Murota2021}.

In our search environment, each compatible report profile
$y=(y_i)_{i\in\cO}$ induces the valuation
\begin{equation}
 U_y(A)=U\bigl((y_i)_{i\in A}\bigr),
 \qquad A\subseteq\cO.
 \label{eq:deterministic-residual}
\end{equation}
Here $U_y(A)$ is the stopping payoff after each option $i\in A$
reports $y_i$. By order invariance, the order of these
inspections does not matter. We apply the preceding definition of gross
substitutes to $U_y$.

\begin{theorem}[Gross substitutes is necessary]
\label{thm:deterministic-gs-necessity}
A uniformly optimal index rule on the full class of report distributions requires
$U_y$ to satisfy gross substitutes for every compatible report
profile $y$ for which $U_y$ is nondecreasing in the inspected set.
\end{theorem}

The proof shows that  violation  of GS  will lead to suboptimality of an index rule in deterministic
search problems, where the option payoff is known prior to search, but inspection is still required to select those options. 
First, a violation of submodularity allows inspecting two options together
to be profitable although both singleton menus stop. This outcome implies the stopping decisions suggested by an index rule are not optimal.
Second, if submodularity holds but GS fails, some inspection costs produce
unique optimal inspected sets
\[
 \{i,k\}\longmapsto\{k\},\qquad
 \{j,k\}\longmapsto\{k\},\qquad
 \{i,j,k\}\longmapsto\{i,j\},
\]
where  the set to the left of $\longmapsto$ is the menu and that to the right is the set of options that is optimally inspected and selected from the menu. The pair menus, $\{i,k\}$ and $\{j,k\}$, imply $k$ should have an index higher than that of $i$ and $j$. But in the triple, inspecting $k$ first is strictly inferior. This outcome contradicts an index rule that uses the same distributions, costs, and index inputs across menus. Appendix~\ref{app:deterministic-gs}
gives the proof.

With deterministic reports, search
reduces to a static  choice problem. In computer science,
the \emph{marginal-gain greedy algorithm} repeatedly adds the option
with the largest positive one-inspection net gain and stops when none
is positive. It solves this problem for every price vector if and only
if the valuation satisfies GS \citep[Theorem~3.2]{PaesLeme2017}.
Greedy is an index rule whose index is the one-inspection net gain. %Singleton optimality forces every uniformly optimal index to use the same stopping test away from zero-gain ties, but not the same ranking of profitable options.
Theorem~\ref{thm:deterministic-gs-necessity} shows that other index
formulas do not relax the necessary GS restriction.

\subsection{Pure bundle search}
\label{sec:pure-bundle-search}

Inspecting option $i$ reveals a direct
inspection payoff $D_i$ and a selection value $S_i$. The pairs
$(D_i,S_i)$ may have arbitrary integrable joint distributions and are
independent across options. Direct inspection payoffs may be correlated
with selection values and are retained whether or not the option is
selected. Economically, $D_i$ is a stochastic offset to the inspection
cost and can make the adjusted cost $c_i-\E D_i$ nonpositive. Fix a
bundle-cost table $\rho$ with $\rho(\varnothing)=0$. An infinite cost
excludes a bundle.\footnote{When $\rho$ takes infinite values, $-\rho$ satisfies gross substitutes when the exchange conditions \eqref{eq:mnat-transfer}--\eqref{eq:mnat-swap} hold on bundles with finite cost.} 
At history $h$, stopping pays
\begin{equation}
 U(h)=\sum_{i\in\cI(h)}D_i+
 \max_{B\subseteq\cI(h)}\{S(B)-\rho(B)\},
 \qquad S(B)=\sum_{i\in B}S_i.
 \label{eq:pure-bundle-payoff}
\end{equation}

If $c_i>\E D_i$, define option $i$'s reservation price $z_i$ by
\begin{equation}
 \E(S_i-z_i)^+=c_i-\E D_i.
 \label{eq:pure-bundle-reservation}
\end{equation}
The \emph{replacement threshold} is the selection value at which the
best bundle containing $i$ ties the best bundle already available,
\begin{equation}
\begin{aligned}
 \tau_i(h)
 \equiv {}&\max_{B\subseteq\cI(h)}\{S(B)-\rho(B)\}
 -\max_{B\subseteq\cI(h)}\{S(B)-\rho(B\cup\{i\})\}.
\end{aligned}
 \label{eq:pure-replacement-threshold}
\end{equation}
Inspect options with $c_i\leq\E D_i$ first, in any fixed order. Among
the remaining options, inspect one with the largest positive gap
$z_i-\tau_i(h)$, and stop when no positive gap remains.

\begin{theorem}[Pure bundle search]
\label{thm:pure-bundle-search} 
Fix the pure-bundle payoff in \eqref{eq:pure-bundle-payoff} and take the
comparison class to contain all profiles of integrable pairs $(D_i,S_i)$,
independent across options. A uniformly optimal index exists on this class if
and only if $-\rho$ is gross substitutes. When $-\rho$ is gross substitutes,
the preceding rule is optimal at every admitted history and submenu for every
nonnegative inspection-cost vector.\footnote{When direct inspection payoffs are absent, combining
\citet{Singla2018}'s search construction with greedy optimality under GS
\citep{PaesLeme2017} yields a different optimal search policy.}
\end{theorem}

 Option \(i\)'s reservation price \(z_i\) summarizes
its selection-value distribution, including its mean and upside,
relative to its net inspection cost. Its replacement threshold
\(\tau_i(h)\) measures the opportunity cost of selecting it given the
alternatives already inspected. In Pandora's problem this threshold is
common and governs stopping without changing the inspection ranking.
With bundles, thresholds can differ, so an option with a lower
reservation price can have higher priority. A favorable inspection can
therefore redirect search by raising the opportunity cost of selecting
substitutes, even though unopened options' reservation prices and value
distributions remain unchanged.

\paragraph{Permissible bundle costs.}
The requirement that $-\rho$ satisfy GS permits both capacity constraints
and nonlinear selection costs. Setting $\rho(B)=0$ gives additive
selection, while setting it to zero for $|B|\leq K$ and $+\infty$
otherwise limits selection to $K$ options. More generally, $\rho(B)$ may
be any increasing convex function of $|B|$, so each additional selection
costs weakly more.

If all options are interchangeable in $\rho$, they have a common
replacement threshold. The pure-bundle rule then takes the
reservation-price form of Pandora's rule: it inspects an option with the
highest reservation price and stops when that price does not exceed the
common threshold.

\paragraph{Eventual inspection.}
Often we need to know only whether an option is eventually inspected,
not the entire search path. The following static comparison identifies
this event and supplies the omission probabilities used to prove
Theorem~\ref{thm:pure-bundle-search}. Section~\ref{sec:effective-values}
later uses the same effective values to characterize eventual selection.

Fix a history $h$ at which all remaining adjusted inspection costs
are positive, and fix $i\in\cR(h)$. Presample the remaining selection
values and define
\[
W_k=\min\{S_k,z_k\},\qquad k\in\cR(h).
\]
Consider two static bundle problems. In the first, $i$ is offered at
$z_i$, every other unopened option $k$ is offered at $W_k$, and
inspected options retain their realized values. The second problem
removes $i$. They are represented as
\begin{equation}
\begin{aligned}
\Pi_i(h)
&\equiv
\max_{\substack{C\subseteq\cI(h)\\ B\subseteq\cR(h)}}
\left\{
S(C)+z_i\one_{\{i\in B\}}
+\sum_{k\in B\setminus\{i\}}W_k
-\rho(C\cup B)
\right\},\\
\Pi_{-i}(h)
&\equiv
\max_{\substack{C\subseteq\cI(h)\\
                B\subseteq\cR(h)\setminus\{i\}}}
\left\{
S(C)+\sum_{k\in B}W_k-\rho(C\cup B)
\right\}.
\end{aligned}
\label{eventual_inspection_bundle}
\end{equation}
We denote $\Delta_i(h)\equiv\Pi_i(h)-\Pi_{-i}(h)$ as the payoff gain by including $i$.  It is strictly
positive when every maximizing bundle in the first problem
contains $i$.

\begin{lemma}[Eventual inspection]
\label{lem:pure-bundle-eventual-inspection}
Suppose $-\rho$ satisfies GS and all remaining adjusted inspection
costs are positive. Away from ties, the pure-bundle rule eventually
inspects $i$ from $h$ if and only if
$\Delta_i(h)>0$ in \eqref{eventual_inspection_bundle}.
\end{lemma}

\begin{proof}
We use two consequences of
Appendix Lemma~\ref{lem:gs-largest-gap}. First, an option with the
strictly largest positive offered-value gap belongs to every maximizing
bundle. Second, if all offered-value gaps are nonpositive, adding no
unopened option is optimal.

We prove the result by induction on the number of unopened options.

\emph{Suppose the rule stops at $h$.}
For all uninspected $k$, $
 W_k-\tau_k(h)
 \leq z_k-\tau_k(h)
 \leq0$.
Thus every option offered in either static problem has a nonpositive
gap. By the second consequence above, adding no unopened option is
optimal in both problems. Their maxima are therefore equal, so
$\Delta_i(h)=0$. 

\emph{Suppose the rule next inspects $i$.}
Away from ties,
\[
 z_i-\tau_i(h)>z_\ell-\tau_\ell(h)
 \qquad\text{for every }\ell\ne i,
\]
and each rival is offered at $W_\ell\leq z_\ell$. Hence $i$, offered
at $z_i$, has the strictly largest positive gap in the static problem.
By the first consequence above, every maximizing bundle contains $i$.
Removing $i$ therefore strictly lowers the maximum, so
$\Delta_i(h)>0$.

\emph{Suppose the rule next inspects some $k\ne i$.}
Let $h_k$ be the history after inspecting
$k$. If $S_k\leq z_k$, then $W_k=S_k$, so moving $k$ from the
remaining menu to the inspected set changes neither static maximum.
If $S_k>z_k$, then $k$, offered at $W_k=z_k$, is the strict positive
gap leader both with $i$ available and with $i$ excluded. Every
maximizing bundle in both problems therefore contains $k$. Replacing
$z_k$ by $S_k$ raises both maxima by exactly $S_k-z_k$, so again
\(
\Delta_i(h)=\Delta_i(h_k)
\).
Since $k\ne i$, option $i$ is eventually inspected from $h$ exactly
when it is eventually inspected from $h_k$. By induction, the latter
holds exactly when $\Delta_i(h_k)>0$, which is equivalent to
$\Delta_i(h)>0$.
\end{proof}

\paragraph{Proof of Theorem \ref{thm:pure-bundle-search}.} The proof extends the symmetric kernel proof in
Section~\ref{sec:capacity-search}. 

\begin{proof}[Proof of Theorem~\ref{thm:pure-bundle-search}]
For necessity, Theorem~\ref{thm:deterministic-gs-necessity}
requires the stopping payoff to satisfy GS for every deterministic
selection-value profile with zero direct inspection payoffs.
This implies GS of $-\rho$, as shown in
Appendix~\ref{sec:joint-neutral-necessity}.

For sufficiency, use the induction from the proof of
Theorem~\ref{thm:symmetric-kernel}, so the proposed continuation is
optimal after either forced first inspection. We follow the same
cost-variation argument as in Section~\ref{sec:capacity-search}.
There, $t$ is a common reservation-price level. Here the index is
the gap $z_\ell-\tau_\ell(h)$, so $t$ denotes a common positive
value of this gap.
Fix $t>0$ above every outsider's current gap, and adjust the costs
of $i$ and $j$ so that
\[
 z_i=\tau_i(h)+t,
 \qquad
 z_j=\tau_j(h)+t.
\]
Presample the outsiders' selection values and set \(
 W_k=\min\{S_k,z_k\}
\) for $k\notin\{i,j\}$.
At the static offers $(z_i,z_j,W)$, the offered-value gaps of $i$
and $j$ both equal $t$, while every outsider $k$ has gap
\[
 W_k-\tau_k(h)
 \leq z_k-\tau_k(h)<t.
\]
Appendix Lemma~\ref{lem:gs-largest-gap} thus gives an optimal
bundle containing $i$ and one containing $j$.

Let $\mathcal G_{ij,h}(t)$ be the event that no maximizing bundle
at these static offers contains both options. Thus
$\mathcal G_{ij,h}(t)$ records whether $i$ and $j$ compete for a
place in the static effective-value bundle. Conditional on $h$, it
depends only on the outsiders' realized selection values through
their effective values $W$, and it is symmetric in $i$ and $j$.

Suppose we force $j$ first. Lemma~\ref{lem:pure-bundle-eventual-inspection}
reduces eventual inspection of $i$ to the static problem in which $i$
is offered at $z_i$, $j$ at $S_j$, and the outsiders at $W$. If
$S_j<z_j$, then $i$ has the strictly largest positive gap and is
included in every maximizing bundle. If $S_j>z_j$, all bundles
containing $j$ gain the same amount $S_j-z_j$. On
$\mathcal G_{ij,h}(t)$, a maximizing bundle contains $j$ but not $i$,
and every bundle containing both remains strictly below it. Outside
this event, a maximizing bundle containing both remains maximizing
and, away from ties, no maximizing bundle excluding $i$ matches it.
Away from ties (see
Appendix~\ref{sec:pure-bundle-omission-proof}), this gives
\begin{equation}
\begin{aligned}
 i\text{ is omitted after }j
 &\iff S_j>\tau_j(h)+t\ \text{and }\mathcal G_{ij,h}(t),\\
 j\text{ is omitted after }i
 &\iff S_i>\tau_i(h)+t\ \text{and }\mathcal G_{ji,h}(t).
\end{aligned}
\label{eq:pure-bundle-omission-identities}
\end{equation}

Write the gap cutoffs as
\[
 C_\ell(h,t)=\E(S_\ell-\tau_\ell(h)-t)^+.
\]
Since
$-\partial_t C_i(h,t)=\bar F_i(\tau_i(h)+t)$, we have the
same regret kernel in both orders:
\[
 \bar F_i(\tau_i(h)+t)\bar F_j(\tau_j(h)+t)
 \Pr_h\!\bigl(\mathcal G_{ij,h}(t)\bigr).
\]
Relative to Section~\ref{sec:capacity-search}, the capacity indicator
is replaced by the probability of a common static competition event.
GS makes replacement thresholds weakly increase with additional
reports, so one-inspection gains decline. Theorem~\ref{thm:symmetric-kernel}
completes the induction. Appendix~\ref{sec:pure-bundle-omission-proof}
handles zero cutoffs, static ties, and endpoints.
\end{proof}

\subsection{Why the bundle-payoff form matters}
\label{sec:gs-insufficient}
The preceding theorem uses more than gross substitutes at each realized
report profile. In \eqref{eq:pure-bundle-payoff}, each selected option
contributes one scalar value, and all interactions among selected options
enter through a fixed bundle-cost table that does not vary with the
realized values. The following rank-dependent payoff lies outside that
class. With deterministic reports, GS still makes marginal-gain greedy
optimal, but under uncertainty report-dependent continuation opportunities
can rule out every uniformly optimal index.

Consider a terminal payoff equal to the highest observed prize plus
half the second-highest, with missing ranks valued at zero. The outside payoff is zero,
and there are no direct inspection payoffs. The payoff fills two positions, weighted $1$ and $1/2$, with the best
two observed prizes, so it satisfies GS for every realized prize
profile.\footnote{Payoffs given by the best
placement of items into positions are called assignment valuations,
and they satisfy GS \citep{PaesLeme2017}.}

Nevertheless, this payoff does not admit a uniformly optimal index
over independent prize distributions. Start with no observed prizes
and consider three options $i,j,k$. Each independently yields either
$2$ or $5$. Options $i,j$ yield $5$ with probability $1/2$ and cost
$9/4$ to inspect. Option $k$ yields $5$ with probability $1/16$
and costs $9/8$.

Expected payoffs by first inspection, including its cost and continuation, are:
\begin{center}
\begin{tabular}{lccc}
\toprule
Menu & First $i$ & First $j$ & First $k$\\
\midrule
$\{i,k\}$ & $82/64$ & -- & $83/64$\\
$\{j,k\}$ & -- & $82/64$ & $83/64$\\
$\{i,j,k\}$ & $88/64$ & $88/64$ & $83/64$\\
\bottomrule
\end{tabular}
\end{center}
Search stops after a high prize or two low prizes. In either pair,
$k$'s lower cost makes it worthwhile to try before the more promising
rival. If it yields a low prize, only one further inspection is
worthwhile, so adding an identical rival does not improve that
continuation. Starting with $i$, however, leaves $j$ as a more
attractive continuation after a low prize than $k$. Adding $j$
therefore improves continuation after $i$, but not after $k$.
Adding $j$ reverses the optimal choice between $i$ and $k$, although
their permitted index inputs are unchanged. No index can reconcile
these choices.

The example does not contradict Theorem~\ref{thm:pure-bundle-search}:
its rank-dependent selection payoff cannot be represented by additive
option values and one fixed bundle-cost table. It instead shows that
pointwise GS is insufficient on a broader stochastic selection domain.

\subsection{Selection-payoff characterization}
\label{sec:selection-payoff-characterization}

The fixed bundle-cost form is therefore substantive rather than merely
notational. At this point we do not impose
\eqref{eq:pure-bundle-payoff}. The stopping payoff may be any
order-invariant function of the inspected reports on the stated report
domain. To characterize the bundle-payoff form, temporarily treat
$\tau_i(h)$ as a permitted threshold that depends only on observed reports
and the fixed technology, without assuming that it comes from a bundle-cost
table.
Consider rules of the preceding form: inspect options whose expected
direct payoff covers their cost, and otherwise rank each option by its
reservation price minus its permitted threshold. Suppose direct
inspection payoffs can be varied while holding selection reports fixed
and enter the stopping payoff additively. Take the comparison class to
include every profile of independent integrable reports, including all
compatible deterministic reports.

\begin{theorem}[Selection-payoff characterization]
\label{thm:joint-representation}
The preceding index is uniformly optimal on this class for some
permitted thresholds if and only if the stopping payoff has the form
\eqref{eq:pure-bundle-payoff} for a fixed bundle-cost table $\rho$ such
that $-\rho$ is gross substitutes. The table $\rho$ and its replacement
thresholds are unique.
\end{theorem}

\begin{proof}
This is the no-topic specialization of
Theorem~\ref{thm:joint-representation-extended} in
Appendix~\ref{app:joint-identification}. The appendix result is stronger:
it permits a fixed component $\Phi(h)$ generated by overlapping
inspection benefits and shared reports. It holds that component and the
reporting technology fixed, however, and identifies only the selection
payoff. Deterministic one-option reports force each selection increment
to have the hinge form $(s-\tau_i(h))^+$. Lemma~\ref{lem:hinge-integration} in Appendix integrates these
increments into a unique bundle-cost table, while deterministic
menu comparisons require its negative to satisfy gross substitutes.
\end{proof}

\subsection{Starting with familiar products}
\label{sec:familiar-products}

Suppose search begins at an admitted history $h_0$ at which some
products' selection values are already known. For
$B\subseteq\cR(h_0)$, define the residual bundle cost
\[
\begin{aligned}
 \rho_{h_0}(B)
\equiv {}&\max_{C\subseteq\cI(h_0)}\{S(C)-\rho(C)\}
 -\max_{C\subseteq\cI(h_0)}
 \{S(C)-\rho(C\cup B)\}.
\end{aligned}
\]
This is the loss in optimized payoff from familiar products when the
bundle $B$ of new products is added.

\begin{proposition*}[Search from an inspected history]
Maintain the pure-bundle payoff and the independence and integrability
assumptions of Theorem~\ref{thm:pure-bundle-search}, but do not assume
that $-\rho$ is gross substitutes on the full product set. If
$-\rho_{h_0}$ is gross substitutes on the remaining options, the
pure-bundle rule is optimal at $h_0$ and every continuation history and
submenu, for every nonnegative inspection-cost vector.
\end{proposition*}

To see this, optimize first over selections from the familiar products
and subtract the current stopping payoff. The continuation problem has
the pure-bundle form in \eqref{eq:pure-bundle-payoff}, with bundle cost
$\rho_{h_0}$, so Theorem~\ref{thm:pure-bundle-search} applies to the
reduced problem. The replacement thresholds in the reduced problem
coincide with those in the original continuation problem. If $-\rho$ is
gross substitutes on the full product set, then $-\rho_{h_0}$ inherits
gross substitutes. The proposition also applies when the full condition
fails but the realized residual problem satisfies it. Because
$\rho_{h_0}$ depends on the familiar values observed at $h_0$, the
residual condition is history specific.

The rule can therefore accommodate complementarities between familiar
products and options still to inspect, provided that optimizing over the
familiar products leaves gross substitutes among the remaining options.
A currently valuable familiar product can complement prospective
additions and nevertheless be displaced by a sufficiently attractive
new package.\footnote{For example, let bundles of one, two, or three options cost
$4$, $7$, or $13$, respectively. At $h_0$, one familiar product is
worth $5$, and options $i,j$ remain. The familiar product complements
either newcomer but is displaced if $S_i=S_j=10$. The residual
bundle costs are $\rho_{h_0}(\varnothing)=0$,
$\rho_{h_0}(\{i\})=\rho_{h_0}(\{j\})=3$, and
$\rho_{h_0}(\{i,j\})=8$.
For either singleton, the familiar product stays, giving residual
cost $7-4=3$. For the pair, it is dropped, giving residual cost
$7+(5-4)=8$, including the current payoff of $1$ forgone. Since
$\rho_{h_0}$ is increasing and convex in the number of newcomers
selected, $-\rho_{h_0}$ is GS.}

With one unfamiliar product left to inspect, the residual GS condition
is automatic, allowing arbitrary complementarities with familiar
products. This interpretation is relevant to new-product demand, where
consumers assess an unfamiliar product together with familiar
alternatives and may revise their existing consumption bundle, as in
\citet{Gentzkow2007}.

\section{Selection and overlapping inspection benefits}
\label{sec:canonical-class}
\label{sec:overlapping-benefits}

\subsection{Bundle search with increasing net inspection costs}
\label{sec:joint-model}

Section~\ref{sec:laminar-overlap} already shows that overlapping
inspection benefits alone can admit a simple index, while
Section~\ref{sec:bundle-search} isolates competition in terminal bundle
selection. We now impose conditions sufficient to combine the two
forces in one model. C2 and C4 retain the laminar and declining-benefit
structure used in Section~\ref{sec:laminar-overlap}. C3 extends that
example's proportional report structure to the joint distribution of
selection values and shared discoveries, while C1 aligns family members'
selection roles and replacement thresholds. An inspection can then
affect priorities through two dimensions: its selection report changes
replacement thresholds and competition in the terminal bundle, while its
discoveries change the net costs of related future inspections. Together
with gross substitutes, these conditions align the two channels so that
the pairwise-regret comparison remains symmetric.

Inspecting an option can raise the net costs of inspecting related
options. A family can represent a product category or technological
approach, with cost increases shared throughout the family or confined
to nested subgroups. We formulate these interactions through overlapping
inspection benefits, described below in the language of topics and
discoveries. This language is natural for knowledge accumulation. The
same formulation also represents increasing net inspection costs, as
the accounting below shows.

\paragraph{Reports and payoffs.}  
There are finitely many topics, and $E_i$ contains the topics option $i$ can report. Its report $Y_i$ consists of a direct inspection payoff $D_i$, a real selection value $S_i$, and topic prizes $X_{ie}$ for $e\in E_i$. A selection value or topic prize may be absent. Components of the same report may arrive together and be dependent. The report vectors $Y_i$ are independent across options. Direct inspection
payoffs and selection values, when present, may be signed and have
finite absolute means. Each topic prize is either absent or
real-valued, and the discovery vector has finite support.

At history $h$, the \emph{pool} for topic $e$ contains all the prizes
$X_{ie}$ reported for that topic by inspected options. Equal prize values
reported by different options are recorded separately. The function
$\Phi_e$ specifies how much the discoveries on topic $e$ are worth
together: $\Phi_e(P)$ is their total benefit when the pool is $P$. This
benefit is retained regardless of the final selection, and $\Phi(h)$
sums these topic benefits. Each known, finite topic payoff $\Phi_e$ is nondecreasing under insertion and satisfies $\Phi_e(\varnothing)=0$. For example, $\Phi_e(P)=\max(\{0\}\cup P)$ retains the best discovery, while $\Phi_e(P)$ may instead equal the sum of the $q$
highest positive prizes in $P$. The fact-collection example in Section~\ref{sec:laminar-overlap} is the binary special case in which each $X_{ie}$ is either
absent or equal to one, at most one topic is reported by each
inspection, and
\(
 \Pr(X_{ie}=1)=\alpha_i\lambda_e
\).
The topic payoff is
\(
 \Phi_e(P)=w_e\one_{\{P\ne\varnothing\}}
\).
The first report reveals fact $e$, while later reports of the same fact
add no value.

Write $\cI_S(h)$ for inspected options with selection values. 
For a fixed bundle-cost table $\rho$ with $\rho(\varnothing)=0$, assume
\begin{equation}
 U(h)=\sum_{i\in \cI(h)}D_i+\Phi(h)
       +\max_{B\subseteq \cI_S(h)}\{S(B)-\rho(B)\},
 \qquad S(B)=\sum_{i\in B}S_i.
 \label{eq:joint-payoff}
\end{equation}
The first two terms are the inspection payoffs: direct payoffs and
overlapping benefits, which are kept under every terminal choice. The last
term is the bundle-selection payoff characterized in
Theorem~\ref{thm:joint-representation}. The present model adds the
overlapping inspection payoff $\Phi(h)$. The searcher selects a bundle of
inspected options with selection values, possibly none, and pays its bundle
cost. Retain the bundle-cost and extended-value GS conventions from
Section~\ref{sec:pure-bundle-search}.

  The inspection payoffs determine the \emph{net
inspection cost} that selection must justify. Let
\begin{equation*}
 g_i(h)\equiv \E_h[\Phi(h_i)-\Phi(h)],
 \qquad
 \kappa_i(h)\equiv c_i-\E D_i-g_i(h).
\end{equation*}
The searcher can therefore maximize expected final selection payoff
minus the expected sum of future net inspection costs, with each cost
evaluated immediately before its inspection. When discoveries reduce
an unopened option's expected inspection benefits, its net cost rises.
The increases can depend on which options were inspected and what they
revealed, rather than only on the number of inspections.

Overlapping discoveries provide the additional history-dependent offset
$g_i(h)$. For an option without discoveries, $g_i(h)=0$, and the net cost
$\kappa_i(h)$ may be nonpositive when direct and overlapping inspection
benefits together cover $c_i$.

\begin{figure}[!t]
\centering
\begin{tikzpicture}[
  x=1cm,y=1cm,
  line join=round,
  every node/.style={font=\fontsize{10}{12}\selectfont},
  family/.style={rounded corners=6pt, line width=.6pt},
  topic/.style={line width=.7pt},
  option/.style={rounded corners=3pt,draw=blue!48!black,
                fill=white!85!blue,line width=.45pt}
]
  % Family panels, with the topics drawn inside their respective families.
  \draw[family,draw=blue!60!black,fill=blue!5]
       (0.05,0.08) rectangle (7.45,5.85);
  \draw[family,draw=green!50!black,fill=green!5]
       (7.68,0.08) rectangle (11.82,5.85);
  \draw[family,draw=violet!65!black,fill=violet!5]
       (12.05,0.08) rectangle (15.10,5.85);

  \node[font=\large\bfseries,text=blue!55!black] at (3.75,5.55)
       {Family 1};
  \node[font=\large\bfseries,text=green!45!black] at (9.75,5.55)
       {Family 2};
  \node[font=\large\bfseries,text=violet!60!black] at (13.57,5.55)
       {Family 3};

  % Family F_1. The largest group e_0 CONTAINS e_1, e_2 and e_3.
  % Groups e_1 and e_2 are disjoint; group e_3 lies inside e_1.
  \draw[topic,draw=blue!70!black,fill=blue!11]
       (3.75,3.29) ellipse [x radius=3.44,y radius=1.79];
  \draw[topic,draw=green!57!black,fill=green!14]
       (2.40,3.17) ellipse [x radius=1.82,y radius=.98];
  \draw[topic,draw=violet!70!black,fill=violet!11]
       (5.77,3.16) ellipse [x radius=1.14,y radius=.73];
  \draw[topic,draw=red!62!black,fill=red!10]
       (2.40,2.78) ellipse [x radius=1.02,y radius=.34];

  \node[align=center] at (3.75,4.65)
       {$e_0\!:\!\{A,B,C\}$\\[-1pt]\scriptsize shared by all};
  \node[align=center] at (2.40,3.63)
       {$e_1\!:\!\{A,B\}$};
  \node[align=center] at (5.77,3.16)
       {$e_2\!:\!\{C\}$};
  \node[align=center] at (2.40,2.78)
       {$e_3\!:\!\{A\}$};

  % Family F_2.
  \draw[topic,draw=olive!72!black,fill=yellow!13]
       (9.75,3.29) ellipse [x radius=1.78,y radius=1.78];
  \draw[topic,draw=orange!80!black,fill=orange!13]
       (9.75,2.77) ellipse [x radius=1.08,y radius=.64];
  \node[align=center] at (9.75,4.48)
       {$e_4\!:\!\{D,E\}$\\[-1pt]\scriptsize shared by both};
  \node at (9.75,2.77) {$e_5\!:\!\{D\}$};

  % Family F_3.
  \draw[topic,draw=red!65!black,fill=red!10]
       (13.57,3.31) ellipse [x radius=1.31,y radius=1.20];
  \node at (13.57,3.31) {$e_6\!:\!\{F\}$};

  % Each box lists the topics potentially reported by that option.
  \draw[option] (0.19,.34) rectangle (2.50,1.34);
  \draw[option] (2.60,.34) rectangle (4.90,1.34);
  \draw[option] (5.00,.34) rectangle (7.31,1.34);
  \node[align=center] at (1.345,.84)
       {\textbf{A}\\[-1pt]{\fontsize{7.4}{9}\selectfont $E_A=\{e_0,e_1,e_3\}$}};
  \node[align=center] at (3.75,.84)
       {\textbf{B}\\[-1pt]{\fontsize{7.4}{9}\selectfont $E_B=\{e_0,e_1\}$}};
  \node[align=center] at (6.155,.84)
       {\textbf{C}\\[-1pt]{\fontsize{7.4}{9}\selectfont $E_C=\{e_0,e_2\}$}};

  \draw[option] (7.82,.34) rectangle (9.72,1.34);
  \draw[option] (9.79,.34) rectangle (11.68,1.34);
  \node[align=center] at (8.77,.84)
       {\textbf{D}\\[-1pt]{\fontsize{7.4}{9}\selectfont $E_D=\{e_4,e_5\}$}};
  \node[align=center] at (10.735,.84)
       {\textbf{E}\\[-1pt]{\fontsize{7.4}{9}\selectfont $E_E=\{e_4\}$}};

  \draw[option] (12.38,.34) rectangle (14.77,1.34);
  \node[align=center] at (13.575,.84)
       {\textbf{F}\\[-1pt]{\fontsize{7.4}{9}\selectfont $E_F=\{e_6\}$}};
\end{tikzpicture}
\caption{Families and topic groups. Each ellipse is a set
of options reporting one topic. These sets are nested or disjoint. The boxes show the topics each
option can report. Options in a family have interchangeable
selection roles even when their topics differ.}
\label{fig:family-topic-groups}
\end{figure}
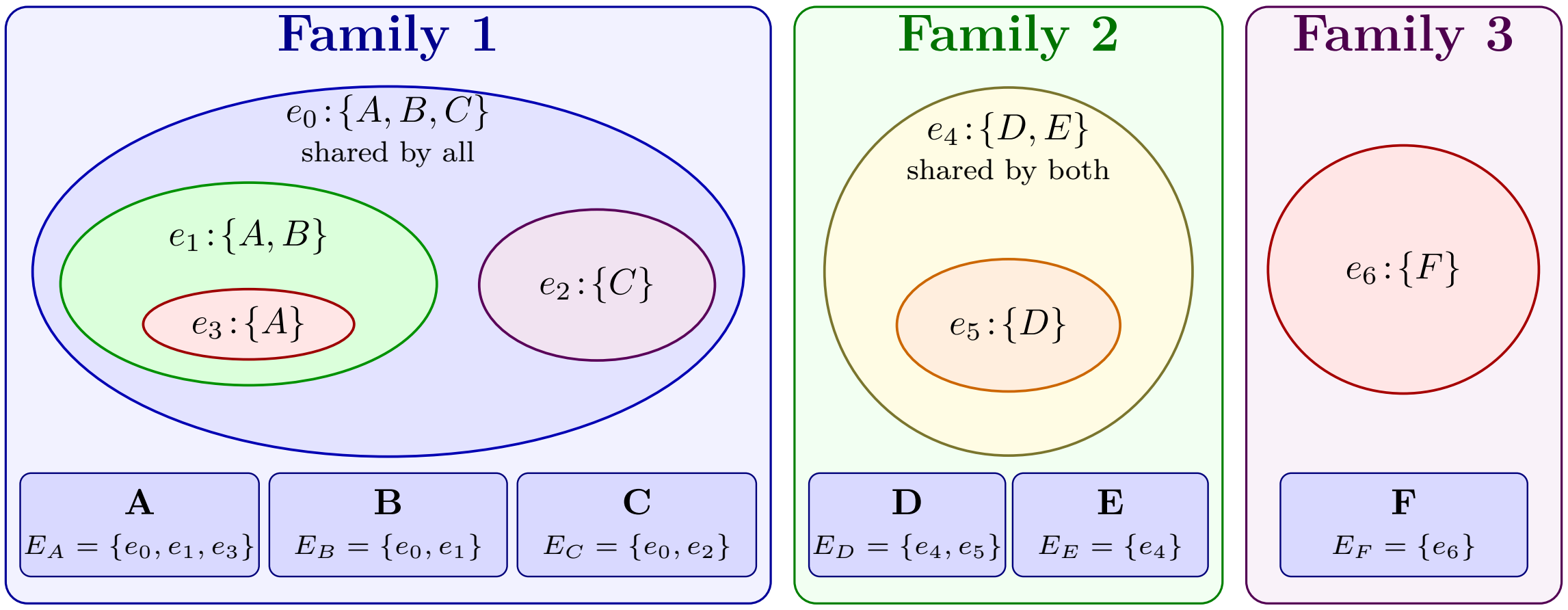

For each topic, the options capable of reporting it form a \emph{topic group}. The distinct maximal topic groups define the \emph{families}. An option without topics is a singleton family. In Figure~\ref{fig:family-topic-groups}, $A,B,C$ share $e_0$,
but only $A,B$ share $e_1$. Thus a discovery of $e_1$ by $A$
can raise $B$'s net inspection cost without changing $C$'s.

\paragraph{C1. Interchangeable selection roles.}
\label{ass:joint-family-exchangeability}
Assume that permuting option identities within a family leaves the cost of
every selected bundle unchanged. Different families may interact through
selection. The bundle-cost classes described in
Section~\ref{sec:pure-bundle-search} remain admissible. For example, the
bundle cost may combine an increasing convex cost of total bundle size with
separate increasing convex costs of the number selected from each family
\citep[Note~6.11]{Murota2003}.

\paragraph{C2. Laminar topic groups.}
\label{ass:joint-groups}
Assume the topic groups are \emph{laminar}, meaning any two are nested
or disjoint. As Figure~\ref{fig:family-topic-groups} illustrates, members
of a family share one or more topics, while additional topics
may be available only to subgroups. Different families share no topics.

\paragraph{C3. Shared report distributions.}
\label{ass:joint-reports}
An inspection may produce a selection value, discoveries,
both, or neither. For any two family members, discard
direct inspection payoffs and topics not shared by the pair. Conditional on the
remaining report being nonempty, we assume its joint distribution is
the same for both options. The probabilities of a nonempty
report are proportional to their reporting rates. Let
$\alpha_i>0$ be option $i$'s reporting rate.  Lemma~\ref{lem:joint-rate-inputs} in Appendix shows that $\alpha_i$ can be determined from each option's own distribution and the fixed topic groups.

For $i,j$ in a family, their selection values and shared discoveries satisfy
\begin{equation}
 \frac{\Pr\bigl((S_i,(X_{ie})_{e\in E_i\cap E_j})\in A\bigr)}{\alpha_i}
 =
 \frac{\Pr\bigl((S_j,(X_{je})_{e\in E_i\cap E_j})\in A\bigr)}{\alpha_j}
 \label{eq:joint-compatibility}
\end{equation}
for every set $A$ excluding the all-absent report.
C3 restricts the joint distribution of the shared components,
which may be correlated.

\paragraph{C4. Declining marginal benefits.}
\label{ass:joint-declining-gains}
For an option $i$ that reports topic $e$ with positive probability,
the expected gain in the topic payoff is
\begin{equation*}
 \E\!\left[\Phi_e(P\cup\{X_{ie}\})-\Phi_e(P)\mid X_{ie}\text{ is reported}\right].
\end{equation*}
By C3, it does not depend on which option reports $e$. Assume it
weakly falls as the permitted pool $P$ expands.

\paragraph{Discussion.}
Before search, the searcher knows each option's inspection cost,
direct-payoff distribution, topic coverage, and reporting rate.
Within a family, however, no further information distinguishes
selection roles or the distribution of shared reports conditional
on their being nonempty. The searcher therefore treats selection
roles as interchangeable under $\rho$ (C1) and assigns a common
conditional joint distribution to selection values and shared
discoveries (C3).

When a category shares general inspection resources and its nested
subcategories share specialized resources, the groups of options
using each resource are nested or disjoint, hence C2.
This reasoning applies to knowledge accumulation: general
techniques are available throughout a category and specialized techniques
within nested subcategories. Examples include photography skills or
 investment techniques.

As inspections deplete a fixed pool of low-cost testing resources,
the expected cost savings from further inspections weakly decline.
This gives the declining marginal benefits in C4 and raises net
inspection costs. For example, trials of
machines serving the same production role may use a common stock of
prepared test materials. Once that stock is exhausted, further trials
require more costly preparation, while testing other machine types uses
separate resources.
Families may represent camera types, neighborhoods, game genres, or
asset classes.\footnote{An investor may have a limited allocation of
low-cost due-diligence services for each asset class, with additional
evaluations costing more. For games and cameras, net inspection costs may
instead rise as trials supply entertainment within a genre or usable
photographs for an assignment. Once these needs are satisfied, further
trials provide smaller incidental benefits.}

\paragraph{Why C2 and C3 matter.}
Dropping laminarity can rule out every uniformly optimal index.
Consider a generalist that reveals everything two specialists
can discover together. With either specialist as its only rival,
inspecting the generalist first is strictly optimal. With both
specialists available, they provide the same benefits more
cheaply, so either specialist must be inspected first.\footnote{
Take three initially unknown facts, each worth one. Each specialist
reveals a common fact and a different additional fact at cost
$1/5$, while the generalist reveals all three at cost $4/5$.
Reports are certain, selection values and direct inspection payoffs are absent,
and $\rho=0$. In either pair, the generalist first yields $11/5$,
versus at most $2$ from the specialist first. With both specialists
available, inspecting them yields $13/5$.}
The pair menus therefore require the generalist to rank above
each specialist, contradicting the full-menu choice.
The topic groups for the two specialized facts overlap at
the generalist, but neither contains the other, violating laminarity.

To see why C3 matters, reinterpret the counterexample in
Section~\ref{sec:gs-insufficient} as one topic, with no
selection or direct inspection payoffs. Each inspection reports its prize
to this topic, whose payoff is the largest prize plus half the
second-largest, using zero for missing ranks. The single topic group
is laminar. The example also has declining expected gains for each
source. If the current top prizes are $a\geq b\geq0$, inserting a
prize $x$ adds
\[
 \tfrac12(x-a)^++\tfrac12(x-b)^+.
\]
Further insertions weakly raise both $a$ and $b$, so this marginal
gain weakly declines for every $x$ and hence in expectation under
each source's distribution. Since every option always produces a
nonempty report, C3 would force their reporting rates to be equal
and require them to have the same prize distribution. This fails
because their probabilities of reporting $5$ are $1/2$, $1/2$,
and $1/16$. Thus, without C3, a uniformly optimal index can fail
to exist even when the topic group is laminar and each source has
declining expected gains.

\subsection{The generalized Pandora rule}
\label{sec:joint-rule}

The generalized rule chooses both the family to explore and the member to inspect.
It accounts for direct inspection payoffs and discoveries through the
current net inspection cost $\kappa_i(h)=c_i-\E D_i-g_i(h)$.

When $\kappa_i(h)>0$, selection must justify this cost. For an option that reports a selection value with positive probability, the reservation price is the unique solution to
\begin{equation}
 \E_h[(S_i-z_i(h))^+]=c_i-\E D_i-g_i(h).
 \label{eq:joint-reservation}
\end{equation}
An absent selection report contributes zero to this expectation. In a family without selection reports, set $z_i(h)=-\infty$.

Because a report may contain discoveries but no selection value,
generalize \eqref{eq:pure-replacement-threshold} by replacing $\cI(h)$
with $\cI_S(h)$:
\begin{equation}
\begin{aligned}
\tau_i(h)
\equiv {}&\max_{B\subseteq \cI_S(h)}
      \{S(B)-\rho(B)\}-\max_{B\subseteq \cI_S(h)}
      \{S(B)-\rho(B\cup\{i\})\}.
\end{aligned}
\label{eq:joint-threshold-definition}
\end{equation}
The second maximum includes the bundle cost of selecting $i$ but excludes its own selection value. %\footnote{Under GS, a greedy algorithm solves each maximum exactly, starting with $B=\varnothing$ and repeatedly adding the inspected option with the largest positive marginal gain \citep{PaesLeme2017}.} 
A present selection value \(s\) therefore increases the best selection payoff by exactly \((s-\tau_i(h))^+\). Family members have the same threshold because their selection roles are interchangeable.

At each history, apply the following steps in order, restarting after every report and updating marginal benefits and replacement thresholds:
\begin{enumerate}[leftmargin=*,itemsep=2pt,topsep=3pt]
 \item Inspect options with $c_i\leq\E D_i$ first, in any fixed order.
 \item Among the remaining options with $g_i(h)+\E D_i\geq c_i$, inspect one with the largest current surplus per unit of reporting rate, $(g_i(h)+\E D_i-c_i)/\alpha_i$.
 \item Otherwise, among remaining options, inspect one with the largest positive reservation-price gap $z_i(h)-\tau_i(h)$. Stop if no such option exists.
\end{enumerate}

\begin{theorem}[Selection and overlapping inspection benefits]
\label{thm:joint-optimality}
Under \eqref{eq:joint-payoff} and C1--C2, fix a report-distribution
profile satisfying C3--C4. If $-\rho$ is gross substitutes, the
generalized rule is optimal at every admitted history and submenu
for every nonnegative inspection-cost vector.\footnote{The three steps form one index rule in the sense of Section~\ref{sec:uniform-comparisons}. To put the steps on one scale, map a reservation-price gap $u>0$ to $u/(1+u)$ and a normalized surplus $u\geq0$ to $2+u/(1+u)$. Use $4$ in step~1 and $-1$ for nonpositive gaps. Stopping has index $0$. After step~1, apply Theorem~\ref{thm:symmetric-kernel} to the adjusted costs $c_i-\E D_i$ and the positive part of this index, with stopping first at zero ties. The cutoffs are absolutely continuous, as shown in Appendix~\ref{sec:joint-preliminaries}.}
\end{theorem}

With overlapping inspection benefits, steps~2 and~3 order family members by $(g_i(h)+\E D_i-c_i)/\alpha_i$. C3 and their common replacement threshold make this one comparison sufficient. Discoveries can change which member leads by changing $g_i$. Selection reports instead move the common threshold, affecting competition across families and stopping but not the within-family order. A family need not be explored consecutively.

\paragraph{Example: The rule in Figure~\ref{fig:family-topic-groups}.}
Keep the figure's families and each option's topics, interpreting options as
designs. Every inspection costs $4$, direct inspection payoffs are zero,
and reporting rates are one. The firm may deploy at most two designs,
with at most one from each family. Deploying two costs $5$, while
deploying zero or one costs nothing. Use alphabetical order to break
ties. Selection distributions are
\begin{center}
\begin{tabular}{lccc}
\toprule
Family & Options & Selection values & $\Pr(\text{high value})$\\
\midrule
1 & $A,B,C$ & $0,10$ & $1/2$\\
2 & $D,E$ & $0,8$ & $3/4$\\
3 & $F$ & $0,10$ & $3/4$\\
\bottomrule
\end{tabular}
\end{center}

Each inspection reports every topic in its scope. Set
$\Phi_e(P)=\max(\{0\}\cup P)$, so the firm retains each technique
at its best observed quality. Reports $X_{i0}$ on $e_0$ equal $0,4,8$ with
probabilities $1/4,1/4,1/2$. All other topic reports are deterministic,
equaling $2$ for $e_1,e_4,e_6$ and $1$ for $e_2,e_3,e_5$.
Selection values and discoveries are independent within and across
inspections. All pools start empty. The expected further gain on
$e_0$ is $5,2,0$ when its best observed quality is $0,4,8$, respectively.
Initially, $(g_A,g_B,g_C,g_D,g_E,g_F)=(8,7,6,3,2,2)$, so the rule
starts with $A$, whose benefit surplus is $4$.
The selection constraints and increasing marginal deployment cost
make $-\rho$ GS \citep[Note~6.11]{Murota2003}, and C1--C4 hold.

\emph{Selection and inspection benefits jointly redirect search.}
Suppose the first inspection gives $(S_A,X_{A0})=(10,4)$, and also
reveals $e_1$ and $e_3$. The remaining reservation prices are
\[
 (z_B,z_C,z_D,z_E,z_F)
 =\left(6,8,\frac{20}{3},\frac{16}{3},\frac{22}{3}\right),
\]
while $\tau_B=\tau_C=10$ and $\tau_D=\tau_E=\tau_F=5$.
The rule chooses $F$, since its gap $7/3$ exceeds $D$'s $5/3$
and $E$'s $1/3$, while $C$'s gap is $-2$.
Ranking reservation prices alone would instead choose $C$.
Neither return alone justifies testing $F$: its expected selection
gain is $\tfrac34(10-5)=15/4$ and its marginal inspection benefit is
$2$, each below the inspection cost $4$, but together they cover it.
If $S_F=10$, the firm selects $\{A,F\}$ and stops. If $S_F=0$,
the rule inspects $D$ next. Two further paths are recorded in
Appendix~\ref{sec:joint-running-example}.

%With certain unit reports on each topic, diminishing increments of $\Phi_e$ make net inspection costs increase with the number of previous inspections in each topic group. Under the maintained selection and reporting restrictions, nested groups can therefore describe broad category fatigue together with additional fatigue within specialized subcategories, as in consumer bundle shopping or supplier sourcing. Reusable knowledge provides another interpretation of the same structure.

%Comparing cameras within such a family can also teach exposure or image-processing techniques useful regardless of which camera is chosen, including one already owned. The model covers these reusable techniques, but not techniques specific to a particular camera or news about unopened cameras' quality.

%With direct inspection payoffs and selection returns absent, step~2 uses $(g_i(h)-c_i)/\alpha_i$, recovering \eqref{eq:laminar-fact-index} for the fact-collection example. Theorem~\ref{thm:joint-optimality} combines selection and overlapping inspection benefits even when both outputs arrive together and are dependent.

The familiar-products residualization in
Section~\ref{sec:familiar-products} also extends to the combined model.
Because selection reports may be absent, define the residual bundle cost by
\begin{equation}
\begin{aligned}
 \rho_{h_0}(B)
\equiv {}&\max_{C\subseteq\cI_S(h_0)}\{S(C)-\rho(C)\}
 -\max_{C\subseteq\cI_S(h_0)}
 \{S(C)-\rho(C\cup B)\},
 \qquad B\subseteq\cR(h_0).
\end{aligned}
\label{eq:joint-initial-residual-cost}
\end{equation}

\begin{corollary}[Search from an inspected history]
\label{cor:joint-continuation}
Maintain \eqref{eq:joint-payoff} and C1--C4.
If $-\rho_{h_0}$ is gross substitutes on the remaining options,
the generalized rule is optimal at $h_0$ and every continuation
history and submenu, for every nonnegative inspection-cost vector.
\end{corollary}

The proof is in Appendix~\ref{sec:joint-capping-step}.

\paragraph{Summary} Theorems~\ref{thm:deterministic-gs-necessity} and~\ref{thm:joint-optimality} characterize when any uniformly optimal index exists, as shown by the following corollary. The proof is in Appendix~\ref{sec:joint-neutral-necessity}.

\Needspace{7\baselineskip}
\begin{corollary}[Indexability]
\label{cor:joint-index-existence}\label{thm:joint-iff}
Under \eqref{eq:joint-payoff} and C1--C2, take as the comparison
class all report-distribution profiles satisfying C3--C4.
The following are equivalent.
\begin{enumerate}[label=(\roman*),leftmargin=*,itemsep=2pt,topsep=3pt]
\item an index rule is uniformly optimal on this class,
\item the generalized rule is uniformly optimal on this class, and
\item $-\rho$ is gross substitutes.
\end{enumerate}
\end{corollary}
\noindent The same equivalence holds from a fixed admitted history $h_0$, with
$\rho$ replaced by $\rho_{h_0}$.

\subsection{Why the generalized rule works}
\label{sec:joint-why-rule}

\begin{proof}[Proof of Theorem~\ref{thm:joint-optimality}]
Subtract expected direct inspection payoffs from costs and first inspect
all options with nonpositive adjusted cost. Appendix~\ref{sec:joint-preliminaries}
justifies this reduction. For the remaining problem, induct on the
number of unopened options. By Theorem~\ref{thm:symmetric-kernel}, it
is enough to show that two options tied at a positive index above all
outsiders have the same regret kernel. Appendix~\ref{app:joint-proof}
gives the technical details.

\paragraph{Options in different families.}
Suppose $i$ and $j$ are tied in step~3 at a common positive gap $t$.
C1 gives each peer of $i$ the same replacement threshold as $i$.
Because $i$ is the family head, the peer's reservation price is lower,
and C4 prevents it from rising. A peer of $j$ also starts below $j$.
C1 and GS make $j$'s selection report raise that peer's threshold at
least as much as it raises $i$'s, while C4 prevents its reservation
price from rising. Thus no peer of either focal family can intervene.
Any intervening option belongs to a third family. By C2, its
discoveries do not change the focal reservation prices, and C4 can
only lower outsiders' priorities.

The omission decomposition
\eqref{eq:pure-bundle-omission-identities} from the proof of
Theorem~\ref{thm:pure-bundle-search} therefore applies to the two
family heads. Conditional on the common event
$\mathcal G_{ij,h}(t)$, omission requires the forced option's
selection value to exceed its trial reservation price. The deferred
option's cutoff density is its own selection-value tail, so both
orders have regret kernel
\[
 \bar F_i(\tau_i(h)+t)\bar F_j(\tau_j(h)+t)
 \Pr_h\!\bigl(\mathcal G_{ij,h}(t)\bigr).
\]
Appendix~\ref{sec:joint-cross-omission} proves this claim, and
Appendix~\ref{sec:joint-cross-boundaries} treats zero cutoffs, unequal
ranges, and endpoints. If the options tie in step~2, forcing either
leaves the other's positive normalized surplus unchanged. The deferred
option is inspected, so both omission kernels are zero.

\paragraph{Options in the same family.}
Match the first inspection's selection value and all discoveries
shared by $i$ and $j$. C3 permits this joint matching, while C1 gives
the same effect on replacement thresholds in both orders. C2 protects
the deferred leader. Private discoveries only lower peers that cannot
intervene, and an intervening shared discovery changes the matched
continuations equally. C4 prevents marginal benefits from rising.
Conditional on the matched report, the two omission indicators
therefore coincide. Omission requires a nonempty shared report, whose
probability is proportional to the first option's reporting rate. The
cutoff density is proportional to the deferred option's rate. Reversing
the order swaps these factors, so the cost-weighted omission
probabilities coincide. Lemma~\ref{lem:joint-family-omission} in Appendix  gives
the full comparison.

Finally, the adjusted one-inspection gain is
$g_i(h)+\E_h(S_i-\tau_i(h))^+$. C4 lowers $g_i$, GS raises
$\tau_i$, and independence leaves the unopened report distribution
unchanged. Reports therefore weakly lower every remaining gain. The
symmetric-kernel test establishes the inspection order, declining
gains justify stopping, and restoring direct inspection payoffs
completes the induction.
\end{proof}

\section{Effective value representations}
\label{sec:effective-values}

In the undiscounted Weitzman model, reservation prices determine the
search order. Effective values determine eventual selection and
expected payoff without reconstructing that order
\citep{KleinbergWaggonerWeyl2016,Armstrong2017,ChoiDaiKim2018}.
Each option keeps the same effective value throughout search. This
history-independent representation extends to search with direct inspection payoffs
and selection values but no overlapping inspection benefits.
Common deterministic increases in family inspection costs also permit
static demand computation with heterogeneous product values, including
price and quality shifts.
With overlapping inspection benefits, prospective effective values still permit static demand computation, but must be constructed from the discoveries in each draw.

\subsection{Pure bundle search}
\label{sec:scalar-choice-main}

Consider the setting of Theorem~\ref{thm:pure-bundle-search}.
Define the effective value $W_i\equiv \min\{S_i,z_i\}$, with
$z_i=+\infty$ when $c_i\leq\E D_i$.
Write $\cI=\cI(h)$ and let $\cR$ be the remaining menu.

\begin{theorem}[Eventual selection and payoff]
\label{thm:effective-value-selection}
Under the preceding assumptions and gross-substitutes $-\rho$,
optimal expected continuation payoff is
\begin{equation}
 \begin{split}
 V(h,\cR)={}&\sum_{i\in \cI}D_i+\sum_{i\in \cR}(\E D_i-c_i)^+\\
 &+\E_h\max_{C\subseteq \cI,\ B\subseteq \cR}
       \{S(C)+\sum_{i\in B}W_i-\rho(C\cup B)\}.
 \end{split}
 \label{eq:effective-choice-value}
\end{equation}
The pure-bundle rule's terminal selections from $\cI$ and $\cR$ form a
maximizing pair in this static problem almost surely.
\end{theorem}
The proof is in Appendix~\ref{app:scalar-benchmark}.
In Pandora's problem, \eqref{eq:effective-choice-value} becomes $V(h,\cR)=\E_h\max\{\tau,\max_{i\in \cR}W_i\}$ \citep{KleinbergWaggonerWeyl2016}.
In general, the static maximization in
\eqref{eq:effective-choice-value} is a gross-substitutes demand problem,
so the greedy algorithm finds a maximizer \citep{PaesLeme2017}.
When the maximizing pair is unique, it identifies the pure-bundle
rule's terminal selection from that history without constructing any inspection path.

The representation provides a computational basis for estimating bundle
demand under search frictions. Under the uniqueness condition above,
purchase probabilities can be evaluated by integrating over the effective
values, or approximated by simulating them and solving the static
bundle-choice problem for each draw.

Without direct or overlapping inspection payoffs, combining \citet{Singla2018}'s search rule with greedy optimality under GS \citep{PaesLeme2017} yields an optimal search policy and    the effective-value formula in Theorem~\ref{thm:effective-value-selection}.\footnote{
\label{fn:Singla}He first bounds the expected payoff of any search policy by the expected
maximum of a static effective-value problem. He then shows that his
proposed search policy has the same expected payoff as the greedy algorithm applied to the static effective-value problem. Hence when the greedy algorithm selects an
optimal bundle, the search policy attains the bound. 
The greedy algorithm selects an optimal
bundle for every effective-value vector if and only if $-\rho$
satisfies GS \citep{PaesLeme2017}. Singla does not state this
general GS characterization, but he explicitly gives an optimal
search policy under matroid feasibility constraints. In the special case when bundle
costs take only zero and infinity, matroid feasibility is equivalent to GS of $-\rho$.}
Singla's search rule is not represented as an index rule and can give a different search order from ours.\footnote{Optimal inspection policies need not be unique under bundle search. For example, with unconstrained
additive selection and no inspection benefits, two options worth
inspecting individually are optimally inspected in either order,
even when their indices are strictly ordered. Observed search order
therefore need not reveal the ranking of these indices.
Using search-order data to identify bundle preferences requires
accounting for how searchers choose among optimal policies.}

When search begins with some options already inspected, let
$\rho_{h_0}(B)$ denote the loss in optimized payoff from familiar
products when the bundle $B$ of remaining products is added, as defined
in Section~\ref{sec:familiar-products}. The same rule and
effective-value representation remain valid whenever $-\rho_{h_0}$ is
gross substitutes.
Greedy choice on the full set may fail when familiar and new products
are complementary. Applied to the residual problem, however, Singla's
construction remains optimal.

The model without overlapping inspection benefits also includes the
additive exploration-benefit specification of \citet{OlszewskiWeber2015}.
Their specification is obtained in our model by allowing one selection
slot and setting $D_i=g(X_i)$ and $S_i=u(X_i)-g(X_i)$,
where $X_i$ is their underlying prize and $u$ and $g$ are their
payoff functions. Inspection yields $g(X_i)$ regardless of the final
selection, while the selected option contributes the additional
payoff $u(X_i)-g(X_i)$.

\subsection{Deterministically increasing inspection costs}
\label{sec:deterministic-costs}

We now partition the options into exogenous families and allow net
inspection costs to increase deterministically within each family, while
selection-value distributions may differ. Suppose every inspection reveals
an integrable real selection value, independently across options. Let
$n_f(h)$ count the inspected members of family $f$. Take $\kappa_f(r)$ as
the net cost that the selection value must justify for the $r$-th inspection
in family $f$, after any payoff retained regardless of selection has been
netted out. Thus every remaining $i\in f$ has net cost
\begin{equation}
 \kappa_i(h)=\kappa_f(n_f(h)+1)>0,
 \qquad \kappa_f(r+1)\geq\kappa_f(r).
 \label{eq:deterministic-family-costs}
\end{equation}
Within each family, assume there is an ordering satisfying
\begin{equation}
 \E(S_i-t)^+\geq\E(S_j-t)^+
 \quad\text{for every }t\in\R
 \quad\text{whenever }i\text{ precedes }j.
 \label{eq:deterministic-stoploss-order}
\end{equation}
This increasing-convex ordering includes common-shape
location shifts and mean-preserving spreads. Assume that permuting
option identities within a family leaves the cost of every selected
bundle unchanged, while different families may interact through the
bundle cost. Also assume that $-\rho$ is gross substitutes. No topic or
shared-report structure is needed in this deterministic-cost
environment.

The rule computes $z_i(h)$ from $\E(S_i-z_i(h))^+=\kappa_i(h)$ and
uses the replacement threshold in \eqref{eq:pure-replacement-threshold}.
It inspects the option with the largest positive gap $z_i(h)-\tau_i(h)$
and otherwise stops. Within-family ties follow the ordering in
\eqref{eq:deterministic-stoploss-order}.

\begin{theorem}[Increasing costs and effective values]
\label{prop:deterministic-costs}
Under the preceding assumptions:
\begin{enumerate}[label=(\alph*),leftmargin=*,itemsep=2pt,topsep=3pt]
\item \textbf{Optimal index rule.} The preceding rule is optimal
at every admitted history and submenu.

\item \textbf{Static demand representation.} Fix a starting history $h_0$.
Let $i_{f,r}$ be the $r$-th remaining
member of family $f$ in the prescribed order. Define its prospective
reservation price and effective value by
\begin{equation}
 \E(S_{i_{f,r}}-z^*_{i_{f,r}})^+
   =\kappa_f(n_f(h_0)+r),
 \qquad
 W_{i_{f,r}}=\min\{S_{i_{f,r}},z^*_{i_{f,r}}\}.
 \label{eq:deterministic-prospective-values}
\end{equation}
The rule's terminal selection maximizes
\begin{equation}
 \Pi_{h_0}(W)=
 \max_{\substack{C\subseteq\cI(h_0)\\ B\subseteq\cR(h_0)}}
 \left\{S(C)+\sum_{i\in B}W_i-\rho(C\cup B)\right\}
 \label{eq:deterministic-static-value}
\end{equation}
almost surely. The expected value $\E_{h_0}\Pi_{h_0}(W)$ is the optimal
continuation payoff in the net-cost formulation.
\end{enumerate}
\end{theorem}

Families may interact through the GS bundle cost, and several members
of a family may be selected. Under the rule, the within-family inspection
order is fixed before further search. Thus, if $i_{f,r}$ is inspected,
it faces the known cost $\kappa_f(n_f(h_0)+r)$. The pure-bundle
representation therefore applies with these fixed option-specific costs.
These effective values are specific to the starting history and remaining
menu. A different history or menu may require recomputing them.
Under the uniqueness condition in Section~\ref{sec:scalar-choice-main}, purchase
probabilities can therefore be computed by integrating over these values
and solving the static bundle problem. Appendix~\ref{app:deterministic-costs}
proves the theorem by a within-family regret comparison and reuses
the pure-bundle representation to combine families.

\paragraph{Prices and demand.}
Suppose posted prices are observed before search and
$S_i(p)=v_i-p_i+\varepsilon_i$, where the independent shocks have a
common, price-independent distribution within each family. Hold the
cost schedules and $\rho$ fixed as prices vary. At every price vector,
\eqref{eq:deterministic-stoploss-order} holds after ranking family
members by $v_i-p_i$. Starting before any inspections, let $r_i(p)$ be
$i$'s rank and define $a_{f,r}$ by
$\E(\varepsilon_i-a_{f,r})^+=\kappa_f(r)$ for $i\in f$. Then
\begin{equation}
 W_i(p)=v_i-p_i+\min\{\varepsilon_i,a_{f,r_i(p)}\}.
 \label{eq:deterministic-price-values}
\end{equation}
Demand at each price vector can be computed by ranking products,
computing their effective values, and solving the static bundle-choice problem.
This provides a tractable demand model for price competition with
increasing inspection costs. Thus the static demand model behaves as if
perceived product quality depended on prices, because prices determine
each product's inspection position and hence its effective quality.
Product-level purchase probabilities can jump when a price change
reverses the within-family inspection order. With continuously distributed
ex ante heterogeneity in tastes, these rank reversals occur at different
prices across consumers, so aggregate demand can be smooth even though
type-specific purchase probabilities jump, as in
\citet{ChoiDaiKim2018} and
\citet{MoragaGonzalezSandorWildenbeest2023}.

%The assignments in \eqref{eq:deterministic-prospective-values} are specific to the starting history and remaining menu. They remain valid along the rule's family sequences, but an inspection outside those sequences or a change in the remaining menu may require recomputing them. They therefore need not give one representation valid after every admitted history, as required in the next subsection.

\subsection{Prospective effective values and bundle demand}
\label{sec:prospective-representations}
\label{sec:fixed-representations}

With overlapping inspection benefits, reservation prices are path dependent because they depend on
earlier realizations of overlapping inspection benefits. A static demand representation remains available
from any fixed starting history, but we need to construct
each family's inspection sequence and reservation prices for each draw of reports.

Maintain the assumptions of Theorem~\ref{thm:joint-optimality} and suppose
every report supplies a selection value. Fix an admitted history $h_0$, remaining menu $\cR_0$, and $\cI_0=\cI(h_0)$.

\paragraph{Construction of prospective effective values.}
Presample each option's reports regarding overlapping inspection benefits and proceed in two steps.
\begin{enumerate}[label=(\roman*),leftmargin=*,itemsep=4pt,topsep=3pt]
\item \textbf{Initial inspections.} Apply steps~1 and~2 of the generalized
rule, which inspect options whose direct and overlapping inspection
payoffs cover their costs in expectation. Let $A_0$ be the set inspected
and $h^\dagger$ the history when all remaining net costs are positive
or no options remain. Set $W_i=S_i$ for $i\in A_0$.

\item \textbf{Prospective family sequences.} Starting from the pools at
$h^\dagger$, work separately within each family. Choose its remaining
member with the highest $(g_i+\E D_i-c_i)/\alpha_i$. At this prospective
position, compute its reservation price $z_i^*$ from
\eqref{eq:joint-reservation}. Set
$W_i=\min\{S_i,z_i^*\}$, add its reported topic prizes to the pools, and repeat
until the family is exhausted.  
\end{enumerate}

Using the prospective effective values, we can again represent the search problem as a static maximization problem:

\begin{corollary}[Prospective effective values and bundle demand]
\label{cor:prospective-demand}
Under the preceding assumptions and construction:
\begin{enumerate}[label=(\alph*),leftmargin=*,itemsep=2pt,topsep=3pt]
\item \textbf{Static demand representation.} The generalized rule's terminal
selections from $\cI_0$ and $\cR_0$ attain
\begin{equation}
 \Pi_{h_0}(W)=
 \max_{C\subseteq\cI_0,\ B\subseteq\cR_0}
 \left\{S(C)+\sum_{i\in B}W_i-\rho(C\cup B)\right\}
 \label{eq:prospective-demand}
\end{equation}
almost surely.

\item \textbf{Expected payoff.} Let the net inspection payoff from the
initial phase be
\begin{equation}
 G_0(Y)=\sum_{i\in A_0}(D_i-c_i)
       +\Phi(h^\dagger)-\Phi(h_0).
 \label{eq:prospective-initial-payoff}
\end{equation}
If all remaining net inspection costs are positive at $h_0$,
then $G_0=0$.

Then optimal expected continuation payoff is
\begin{equation}
 V(h_0,\cR_0)=\sum_{i\in\cI_0}D_i+\Phi(h_0)
       +\E_{h_0}\bigl[G_0(Y)+\Pi_{h_0}(W)\bigr].
 \label{eq:prospective-continuation-value}
\end{equation}
\end{enumerate}
\end{corollary}

After the initial phase, actual inspections within each family follow
a prefix of its prospective sequence. This is why the construction can recover final
demand without reconstructing the rule's actual
inspections. Lemma~\ref{lem:joint-local-value} in
Appendix~\ref{sec:joint-prospective-construction} establishes the prospective representation
when all remaining net inspection costs are positive. Applying that
result after the initial phase, adding its net inspection payoff $G_0$,
and taking iterated expectations gives the representation in Corollary \ref{cor:prospective-demand}.

In Sections~\ref{sec:scalar-choice-main} and~\ref{sec:deterministic-costs},
the reservation price, $z_i$, can be computed once before drawing values. Here, each draw of
discoveries can change both the family sequences and $z_i$, so the
preprocessing must be repeated. The resulting effective values in
\eqref{eq:prospective-continuation-value} can be
dependent because $z_i$ is path dependent. Under the uniqueness condition in
Section~\ref{sec:scalar-choice-main}, purchase probabilities can be computed by drawing joint report
profiles, constructing these values, solving the static bundle problem,
and averaging selection indicators.

In \citet{Singla2018}, each $z_i$ is computed only
from the option's own primitives. These reservation prices give a common static upper
bound and a search policy that attains it when the static algorithm is
optimal. Here, because $z_i$ depends on earlier discoveries, Singla's approach does not apply directly.

Corollary~\ref{cor:prospective-demand} gives a static representation
using path-dependent effective values.
 Theorem~\ref{thm:fixed-representation-necessity} in Appendix
studies whether this dependence can be avoided by allowing more
general functional forms of the effective values. It gives sufficient
conditions on parameters under which no such representation exists but the index rule
remains valid.

\section{Conclusion}
\label{sec:literature-conclusion}
This paper asks when complicated ordered-search problems can be reduced
to one-dimensional option indices. Pairwise regret compares two possible
first inspections through the value of leaving the other optional. This
logic explains Pandora's rule and yields the
symmetric-kernel test for proposed index rules.

Bundle selection and overlapping inspection benefits create two forms of
displacement. A valuable option can
reduce the appeal of substitutes in the final bundle, while an
inspection can reduce the benefits left for related inspections. Gross
substitutes controls the first force and is necessary for uniform
indexability. For pure bundle search it is also sufficient, and uniform
optimality of the specified index forces the fixed bundle-cost selection
payoff. Under the family and reporting conditions identified here,
sufficiency extends to the combined model. The generalized rule separates upside
from opportunity cost by comparing an option's reservation price with
its replacement threshold. Search priorities can therefore reverse even
when beliefs about unopened options do not change.

Finally, effective values provide a search-theoretic foundation for
static bundle demand. They recover eventual choices and expected payoff
without tracing the realized search path. Under deterministic increases
in inspection costs, prices can also change inspection positions and
effective quality, generating jumps in purchase probabilities. These representations provide a tractable foundation for studying bundle demand, market power, and pricing under costly information acquisition. Beyond the settings
studied here, pairwise regret may remain useful for comparing inspections
even when no uniformly optimal index exists.

\phantomsection

\label{end:main-manuscript}
 
\appendix
\theoremstyle{plain}
\newtheorem{applemma}{Lemma}[section]
\newtheorem{appcorollary}[applemma]{Corollary}

\vspace{1.em}

\section{Regret envelopes and the symmetric-kernel test}
\label{app:regret-envelopes}

\paragraph{Cutoff conventions.}
\label{sec:regret-cutoff-conventions}
On each active cost interval, the proposed index is strictly
decreasing and may jump. At a jump, including the boundary between
inspection and stopping, use either one-sided index value, with stopping
first at a zero tie. At zero cost, use the limiting index value or any
higher index value. The cutoffs $C_i(h,u)$ are continuous,
$C_i(h,0)=\mu_i(h)$, and $C_i(h,u)\to0$ as $u\to\infty$.
These conditions cover skipped index levels by constant cutoffs.
Theorem~\ref{thm:symmetric-kernel} requires
absolute continuity of the cutoffs.

\paragraph{The cost envelope.}
For a fixed continuation policy after $j$, changing $i$'s cost changes
only its expected inspection payment. The policy's expected payoff is
therefore affine in that cost, with slope equal to minus its
probability of eventually inspecting $i$, which lies in $[0,1]$.
Optimizing over these policies makes $V_j(c,c_j)$ one-Lipschitz and
absolutely continuous in $c$. At every differentiability point,
each optimal policy has inspection probability
$-\partial_c V_j(c,c_j)$ \citep{MilgromSegal2002}. At the
remaining null set, choose any optimal policy. Integrating gives
\[
 V_j(0,c_j)-V_j(c,c_j)
 =\int_0^c\sigma_{i\mid j}(c')\,dc'.
\]
Substitution into \eqref{eq:pair-regret-refund} proves
\eqref{eq:eventual-omission-envelope}.

\paragraph{Pandora's boundary cases.}
In Section~\ref{sec:regret-candidate}, derivative and omission
identities hold almost everywhere. Atom levels can distinguish
$\Pr(S_\ell\geq t)$ from $\bar F_\ell(t)$ without changing the
integrals. If $z_j\leq\tau$, omission is certain at trial prices
below $\tau$, preserving the lower bound. The induction
applies at every history and cost vector.

\section{Supporting results for the generalized rule}
\label{app:joint-proof}

This appendix establishes the cost reduction, static GS tools, and family comparisons used in Section~\ref{sec:joint-why-rule}, together with the local value accounting used in Section~\ref{sec:effective-values}. It also supplies the largest-gap and boundary arguments used in Lemma~\ref{lem:pure-bundle-eventual-inspection} and the proof of Theorem~\ref{thm:pure-bundle-search}.

\paragraph{Technical conventions.}\label{sec:regret-regularity}
Report spaces are standard Borel, conditional distributions and history updates are measurable, and terminal values are integrably dominated. Terminal and continuation optima are finite with measurable attainters. Indices are jointly measurable in their permitted inputs and admit finite numerical implementations. Proposed continuations do not depend on sunk cost records.

\subsection{Costs and index cutoffs}
\label{sec:joint-preliminaries}

\paragraph{Cost adjustment.}
Since inspection precedes the independent report, every policy satisfies
\begin{equation*}
 \E[\one_{\{i\text{ inspected}\}}D_i]
 =\E D_i\Pr(i\text{ inspected}).
\end{equation*}
Hence replacing future $D_i-c_i$ by $\E D_i-c_i$ preserves expected payoff. Inspect options with $c_i\leq\E D_i$ first, hiding their reports until the original policy requests them. Unrequested inspections cannot hurt selection or inspection benefits and yield $\E D_i-c_i\geq0$. Retain all reports and realized returns and henceforth consider $c_i>\E D_i$. The reduced problem is order invariant, and free inspections are harmless because selection can ignore them and inspection benefits cannot decrease.

Inspecting $i$ and then stopping gives expected net gain
\begin{equation}
 \E_h[U(h_i)-U(h)]-c_i
 =\E_h(S_i-\tau_i(h))^++g_i(h)+\E D_i-c_i.
 \label{eq:joint-one-inspection-gain}
\end{equation}
Together with \eqref{eq:joint-reservation}, this makes the index positive when $c_i-\E D_i<g_i(h)+\E_h(S_i-\tau_i(h))^+$ and zero when the inequality is reversed, with the stated tie conventions at equality.

Write $C_i(h,u)$ for the cost cutoff in adjusted-cost units in the active range.
Options in step~2 rank above those in step~3, so the
untransformed levels below are compared only within the same step.
In step~3, $u=z_i-\tau_i$ gives
\begin{equation*}
 C_i(h,u)=g_i(h)+\E_h(S_i-\tau_i(h)-u)^+.
\end{equation*}
Absent selection reports contribute zero. An infinite replacement
threshold also makes the selection term zero. In step~2,
$u=(g_i+\E D_i-c_i)/\alpha_i$ gives
\begin{equation*}
 C_i(h,u)=\bigl[g_i(h)-\alpha_i u\bigr]^+.
\end{equation*}
Under the finite numerical implementation in
Section~\ref{sec:joint-rule}, the cutoffs join continuously through
constant segments across skipped index levels. They are absolutely
continuous and vanish above the active ranges. Thus the cutoff
conventions of Theorem~\ref{thm:symmetric-kernel}  apply. Within a family,
the affine cost path used below covers both steps without needing
a separate cutoff-derivative calculation.

\paragraph{Rates and permitted inputs.}\label{sec:joint-rate-inputs}
\begin{applemma}[Reporting rates from permitted inputs]
\label{lem:joint-rate-inputs}
Under C2--C3, rates satisfying C3 can be chosen from each option's own report distribution and the fixed topic groups, unchanged by inspections, costs, or submenus.
\end{applemma}

\begin{proof}

One choice of reporting rates is
\[
\alpha_i=
\begin{cases}
\Pr(S_i\text{ is reported}), & \Pr(S_i\text{ is reported})>0,\\[2pt]
\Pr(X_{ie}\text{ is reported}),
& \begin{aligned}[t]
 &\Pr(S_i\text{ is reported})=0,\\
 &e\in\displaystyle\arg\max_{\substack{f\in E_i\\
 \Pr(X_{if}\text{ is reported})>0}}\bigl|\{k\in\cO\mid f\in E_k\}\bigr|,
 \end{aligned}\\[4pt]
1, & \text{if all selection and topic reports are absent}.
\end{cases}
\]
Ties are resolved by a fixed topic order.
C3 makes positive selection-report probabilities proportional to the original rates within each family. For families without selection reports, a topic has positive reporting probability for all its group members or none. Laminarity makes maximal positive-probability topic groups disjoint, so their members choose the same topic and receive a common rescaling of the original rates. Shared reports between these groups are all absent. Thus the chosen rates satisfy \eqref{eq:joint-compatibility}.
\end{proof}

Use these rates in the generalized rule. Rescaling between families affects only interleaving in step~2, where cross-family regrets vanish. Equal-rate profiles remain available for the converse, whose singleton cutoffs do not depend on the common scale.

\Needspace{9\baselineskip}
\paragraph{Additional paths in the running example.}
\label{sec:joint-running-example}
Maintain the primitives in the example following
Theorem~\ref{thm:joint-optimality}.

\emph{A rejected design redirects search.}
Suppose $(S_A,X_{A0})=(0,4)$. The discoveries $e_1,e_3$ are also
obtained. The remaining marginal benefits are
$(g_B,g_C,g_D,g_E,g_F)=(2,3,3,2,2)$, giving reservation prices
\[
 (z_B,z_C,z_D,z_E,z_F)
 =\left(6,8,\frac{20}{3},\frac{16}{3},\frac{22}{3}\right).
\]
All replacement thresholds are zero, so $C$ is next. It overtakes
$B$, since $A$ provides the benefit on $e_1$ that $B$ would
otherwise provide, while $C$ still offers $e_2$. Treating marginal
benefits as fixed would incorrectly preserve $B$'s initial lead over $C$.

Continue with $(S_C,X_{C0})=(0,8)$, then $S_F=S_D=0$. The rule
follows $A,C,F,D$, leaving $B,E$ with no further marginal benefits.
The ranking of these same two remaining options reverses:
\begin{center}
\begin{tabular}{lccc}
\toprule
History & Cost left for selection & $z_B$ & $z_E$\\
\midrule
After $A$ & $2$ & $6$ & $16/3$\\
After $A,C,F,D$ & $4$ & $2$ & $8/3$\\
\bottomrule
\end{tabular}
\end{center}
Thus $E$ is next. Exhausting overlapping benefits shifts the preference from
greater upside toward a higher mean, since selection must now justify
the entire inspection cost. Inspection costs, selection distributions, and the
replacement thresholds, both zero, are unchanged.

\emph{Testing continues after the selection role is filled.}
Suppose instead that $(S_A,X_{A0})=(10,0)$. No remaining Family~1 design
can improve upon the observed value $10$, but $g_B=5$ and $g_C=6$.
The rule therefore inspects $C$, whose benefit surplus is $2$,
even though its selection benefit is zero. In the main-text branch,
$C$ is never inspected, although only the topic report differs.
Together, the three paths illustrate competition in both selection and
overlapping inspection benefits.

\subsection{Static selection tools}
\label{sec:joint-capping-step}

\paragraph{Threshold bound.}
Optimizing over selections from inspected options gives
the residual bundle-cost table
\[
 \rho_h(B)=\max_{C\subseteq \cI_S(h)}\{S(C)-\rho(C)\}
 -\max_{C\subseteq \cI_S(h)}\{S(C)-\rho(C\cup B)\},
\]
with $\rho_h(\varnothing)=0$ and
$\rho_h(\{i\})=\tau_i(h)$. Adding the modular term $S(C)$
and maximizing over $C\subseteq \cI_S(h)$ preserve
$M^\natural$-concavity \citep[Theorem~6.15]{Murota2003},
so $-\rho_h$ is gross substitutes.
Write $\tau_i(h;w)$ for $i$'s threshold after offering rival
selection values $w$, omitting absent reports.

\begin{applemma}[Threshold bounds under gross substitutes]
\label{lem:joint-threshold-bound}
Suppose $-\rho$ is gross substitutes. For any remaining option
$i$ with finite replacement threshold and any offered rival
selection values $w$,
\begin{equation}
 0\leq \tau_i(h;w)-\tau_i(h)
 \leq \max\bigl(\{0\}\cup
       \{w_k-\tau_k(h)\mid k\ne i\}\bigr).
 \label{eq:joint-leader-bound}
\end{equation}
A remaining identity with infinite singleton cost belongs to no finite-cost
residual bundle and can be ignored in static selection comparisons.
\end{applemma}

\begin{proof}
For any $B$, submodularity of $-\rho_h$ gives
$\rho_h(B\cup\{i\})-\rho_h(B)\geq\rho_h(\{i\})=\tau_i(h)$.
Thus $\sum_{k\in B}w_k-\rho_h(B\cup\{i\})\leq \sum_{k\in B}w_k-\rho_h(B)-\tau_i(h)$.
Taking maxima and using \eqref{eq:joint-threshold-definition} gives
$\tau_i(h;w)\geq\tau_i(h)$.

For the upper bound, let $B^*$ maximize
$\sum_{k\in B}w_k-\rho_h(B)$. By the equivalence between gross substitutes and
$M^\natural$-concavity \citep{FujishigeYang2003},
the exchange condition \eqref{eq:mnat-transfer}--\eqref{eq:mnat-swap}
applied to $v=-\rho_h$, $A=\{i\}$, and $B=B^*$
gives either
\[
\rho_h(B^*\cup\{i\})\leq\rho_h(B^*)+\tau_i(h),
\]
or, for some $k\in B^*$,
\[
\rho_h\bigl((B^*\setminus\{k\})\cup\{i\}\bigr)
\leq\rho_h(B^*)+\tau_i(h)-\tau_k(h).
\]

In the first case, evaluating the include-$i$ maximum at $B^*$ gives
$\tau_i(h;w)-\tau_i(h)\leq0$.
In the second case, evaluating that maximum at $B^*\setminus\{k\}$ gives
\[
\tau_i(h;w)
\leq \rho_h\bigl((B^*\setminus\{k\})\cup\{i\}\bigr)-\rho_h(B^*)+w_k
\leq \tau_i(h)+w_k-\tau_k(h).
\]
Combining  both cases implies the upper bound in
\eqref{eq:joint-leader-bound}. For the infinite-cost assertion, exchange between a finite-cost
bundle $B$ containing $i$ and $\varnothing$ gives
$\rho_h(B)\geq\rho_h(B\setminus\{i\})+\rho_h(\{i\})$, forcing
$\rho_h(\{i\})<\infty$.
\end{proof}

\begin{applemma}[Largest-gap inclusion under gross substitutes]
\label{lem:gs-largest-gap}
Fix a history $h$ and offer each remaining option $k$ a finite value
$w_k$. Suppose $-\rho$ is gross substitutes and put
\[
 F(B)=\sum_{k\in B}w_k-\rho_h(B),
 \qquad
 g_k=w_k-\tau_k(h).
\]
If $g_i=\max_k g_k>0$, some maximizing bundle contains $i$. If \(g_i>0\) and \(g_i>g_k\) for every \(k\ne i\), every maximizing bundle contains \(i\).
If $g_k\leq0$ for every $k$, the empty addition is optimal.
\end{applemma}

\begin{proof}
Let $B$ maximize $F$, and suppose $i\notin B$. Apply the GS exchange
condition to $-\rho_h$, the singleton $\{i\}$, and $B$. In the
transfer case,
\[
 \rho_h(B\cup\{i\})\leq\rho_h(B)+\tau_i(h),
\]
so $F(B\cup\{i\})-F(B)\geq g_i>0$, contradicting optimality of $B$.
In the swap case, for some $k\in B$,
\[
 \rho_h\bigl((B\setminus\{k\})\cup\{i\}\bigr)
 \leq\rho_h(B)+\tau_i(h)-\tau_k(h),
\]
and therefore
\[
 F\bigl((B\setminus\{k\})\cup\{i\}\bigr)-F(B)
 \geq g_i-g_k\geq0.
\]
Hence a maximizing bundle containing $i$ exists. If $i$ is the strict
leader, the last inequality is strict for every $k$, so no maximizing
bundle can exclude $i$.

Finally, $F$ is normalized and submodular because $-\rho_h$ is GS.
Thus, for every finite-cost bundle $B$,
\[
 F(B)\leq\sum_{k\in B}F(\{k\})
      =\sum_{k\in B}g_k.
\]
If every gap is nonpositive, $F(B)\leq0=F(\varnothing)$, proving the
stopping claim.
\end{proof}

\paragraph{Pure-bundle ties and zero cutoffs.}
\label{sec:pure-bundle-omission-proof}
For positive cutoffs, ignore infinite-threshold outsiders, which
belong to no finite-cost bundle under GS. With outsider reports fixed,
the finite static maxima for neither head, only $i$, only $j$,
and both have slopes $0,1,1,2$ in $t$. Thus joint and single-head
maxima tie only at finitely many levels. Fixed reports also give
finitely many possible inspection histories and deferred-head ties
with outsiders or stopping. Excluding these and the countably
many report-atom levels, Fubini gives
\eqref{eq:pure-bundle-omission-identities} almost surely for almost
every $t$.

If $C_i(h,t)=0$, then $\bar F_i(\tau_i(h)+t)=0$ almost everywhere
on that interval, so $i$'s weighted omission kernel vanishes.
In the reverse order, $S_i\leq\tau_i(h)+t$ almost surely. The
low-report argument ensures that a positive-cost deferred $j$ is
inspected, so its omission kernel vanishes as well. The same argument
applies with $i,j$ reversed. Define $\mathcal G_{ij,h}(t)$ to be empty
where a cutoff is zero. No raw omission identity is required for a
free deferred inspection. Cost continuity handles endpoints.

\paragraph{Omission across families.}
\label{sec:joint-cross-omission}
Under \eqref{eq:joint-payoff}, C1--C4, and GS, the omission
identities in \eqref{eq:pure-bundle-omission-identities} also hold for
options $i,j$ in different families with finite thresholds, at
step~3 cutoffs $C_i(h,t),C_j(h,t)$ with positive net costs and a
common gap $t>0$ above every outsider. The event
$\mathcal G_{ij,h}(t)$ is determined by reports outside the two
focal families.

Presample those reports. Let the common history $H$ contain $h$
and intervening reports, including discoveries, but exclude the
first forced report. For finite-threshold options, write
\[
 a_k=\tau_k(H)=\rho_H(\{k\}),\qquad
 d_{k\ell}=\rho_H(\{k,\ell\})-a_k-a_\ell\geq0.
\]
The residual problem inherits GS. Optimizing over whether to select
a newly observed option gives
\begin{equation}
 \tau_k(H+\ell:s)-\tau_k(H)
 =\min\{(s-a_\ell)^+,d_{k\ell}\}.
 \label{eq:pure-pair-threshold-update}
\end{equation}
The GS exchange inequality for $\{k,\ell\}$ and $\{m\}$ gives
\begin{equation}
 d_{k\ell}\geq\min\{d_{km},d_{\ell m}\}.
 \label{eq:pure-pair-triangle}
\end{equation}
Thus $d_{jk}<d_{ij}$ implies $d_{ik}=d_{jk}$. Infinite pair costs
are allowed. Infinite-threshold options have no effect on selection
by Lemma~\ref{lem:joint-threshold-bound}.
They are never inspected in step~3 and can be omitted from this comparison.

The two head prices $z_i=\tau_i(h)+t$ and $z_j=\tau_j(h)+t$
remain fixed. Write $q_k=z_k(H)-a_k$ and $d=d_{ij}$. For outsiders
in other families, we maintain
\begin{equation}
 q_i=q_j=u>0,\qquad q_k<u\quad\text{for every remaining outsider }k.
 \label{eq:pure-common-history-invariant}
\end{equation}
It holds initially with $H=h$ and $u=t$.

Suppose $j$ was inspected first. A remaining member of $i$'s family
shares $i$'s actual threshold and has a lower reservation price,
so cannot precede $i$. For a member $\ell$ of $j$'s family, C1 gives
$a_\ell=a_j$ and $d_{i\ell}=d_{ij}$, while
\eqref{eq:pure-pair-triangle} gives $d_{j\ell}\geq d_{ij}$.
Its actual reservation price is at most $z_\ell(H)<z_j$ by C4.
If $x=(S_j-a_j)^+$, its threshold therefore rises by
$\min\{x,d_{j\ell}\}\geq\min\{x,d_{ij}\}$, at least the increase
for $i$. It also remains below the deferred head. An absent
selection report gives $x=0$.

Thus only options in other families can intervene while the
deferred head has a positive gap. Their actual reservation prices
equal those at $H$, because the forced report contains no topics
they share. Put $A=\min\{x,d\}$. If an outsider $k$ precedes the
profitable deferred $i$, comparison of their gaps gives
\begin{equation}
 b:=d_{jk}<A\leq d,\qquad d_{ik}=b.
 \label{eq:pure-equal-displacement}
\end{equation}
Indeed, $q_k-\min\{x,d_{jk}\}\geq u-A$ and $q_k<u$ imply
$d_{jk}<A$, and \eqref{eq:pure-pair-triangle} gives the equality.
For every remaining outsider $\ell$,
$q_\ell<u-(b-d_{k\ell})^+$.
This is immediate if $d_{k\ell}\geq b$. Otherwise
\eqref{eq:pure-pair-triangle} gives $d_{j\ell}=d_{k\ell}<x$, and
maximality gives $q_\ell-d_{k\ell}\leq q_k-b<u-b$.
After $k$'s report, set $s=(S_k-a_k)^+$, taking $s=0$ if its
selection report is absent. Both head gaps become
$u'=u-\min\{s,b\}>0$, since $b<A<u$. Outsiders' reservation
prices can only fall, so
\begin{equation}
\begin{aligned}
 q'_\ell
 &\leq q_\ell-\min\{s,d_{k\ell}\}\\
 &<u-(b-d_{k\ell})^+-\min\{s,d_{k\ell}\}
 \leq u'.
\end{aligned}
 \label{eq:pure-lead-preservation}
\end{equation}
This preserves the invariant. Members of the two focal families
remain below their heads by the preceding comparison.

If $S_j<z_j$, let $\varepsilon=z_j-S_j>0$. At every common history,
$x=(u-\varepsilon)^+$, so the deferred gap is at least
$u-(u-\varepsilon)^+=\min\{u,\varepsilon\}>0$.
With finitely many outsiders, $i$ is eventually inspected. An absent
selection report gives $x=0$ and $i$ is inspected next. This argument
does not depend on the forced option's sunk cost.

For any reports $S_j>z_j$ and $S_i>z_i$, either $d\geq u$ and both
deferred options are omitted, or $d<u$ and both gaps equal $u-d$.
Any preceding outsider has $d_{ik}=d_{jk}<d$ and the same actual
gap in both orders. Away from ties with a deferred head, fixed
tie-breaking makes both paths inspect their deferred head or choose
the same outsider and preserve the invariant. Their common omission
event depends only on reports outside the focal families. Once a
deferred gap is nonpositive, GS and C4 prevent it from becoming
positive again.

For fixed outsider reports, finitely many common histories give
finitely many head-outsider tie levels. Excluding these and the
countably many atom levels, Fubini gives the identities almost
everywhere in $t$. No independence between selection values and
discoveries within a report is required.

\begin{proof}[Proof of Corollary~\ref{cor:joint-continuation}]
Fix $h_0$ and optimize first over selections from
$\cI_S(h_0)$. After subtracting $U(h_0)$, the continuation
problem has bundle cost $\rho_{h_0}$ and topic payoffs
\[
 \Phi_e^0(P)=\Phi_e(P_{0,e}\cup P)-\Phi_e(P_{0,e}),
\]
where $P_{0,e}$ is the topic's pool at $h_0$.
Future report distributions and inspection costs are unchanged.
Retaining the surviving members of each family, C1--C3 are
inherited, and C4 holds for the shifted topic payoffs.
The replacement thresholds and marginal inspection benefits
coincide with those in the original continuation problem.
Theorem~\ref{thm:joint-optimality}, applied to this reduced
problem, gives the result at every continuation history and submenu.
\end{proof}

\subsection{Prospective effective values and local value accounting}
\label{sec:joint-prospective-construction}

Fix a history $h$ at which every remaining option's adjusted cost satisfies
$\widetilde c_i=c_i-\E D_i>g_i(h)$. Subsequent marginal benefits can only
fall, so all voluntary inspections remain in step~3.
For offered selection values $w$ for remaining options, let
\begin{equation*}
 \Pi_h(w)=\max_{\substack{C\subseteq \cI_S(h)\\ B\subseteq \cR(h)}}
 \left\{S(C)+\sum_{i\in B}w_i-\rho(C\cup B)\right\},
\end{equation*}
omitting absent selection offers. Presample the reports. Within each
family, recursively choose the remaining option with the largest
$(g_i-\widetilde c_i)/\alpha_i$, process its discoveries, and continue.
Use the fixed tie-break order. For an option that can report a selection
value, compute its reservation price at its prospective position from
\eqref{eq:joint-reservation}, and let $W_i$ be the smaller of $S_i$ and that price.
Here $W$ includes all remaining selection offers. Families without selection reports
contribute no selection offers and are never visited in step~3.

\begin{applemma}[Local value accounting]
\label{lem:joint-local-value}
Under \eqref{eq:joint-payoff}, C1--C4, and gross-substitutes $-\rho$,
the proposed rule's expected continuation payoff at such a history is
\begin{equation}
 \sum_{i\in \cI(h)}D_i+\Phi(h)+\E_h\Pi_h(W).
 \label{eq:joint-local-value}
\end{equation}
Its terminal selected bundle maximizes the static objective defining
$\Pi_h(W)$ almost surely.
\end{applemma}

\begin{proof}
This is an evaluation of the proposed rule, not an assertion of its
optimality.

\emph{Consistency.} By C3,
$\E(S_i-z)^+/\alpha_i$ is the same function of $z$ within a family.
Its reservation prices are therefore ordered by
$(g_i-\widetilde c_i)/\alpha_i$. By C1, family members share a
replacement threshold. Reports from other families do not change their
marginal benefits or relative reservation-price ranking. Whenever the
rule visits a family, it consequently chooses the next member of its
prospective sequence. Induction over visits makes actual visits a
prefix of that sequence.

At history $h'$ just before inspecting $k$, it follows that
$W_k=\min\{S_k,z_k(h')\}$. For any other remaining $\ell$ with a selection offer, the prospective
position processes a superset of its family's already observed
discoveries. By C4,
\begin{equation*}
 W_\ell\leq z_\ell(h').
\end{equation*}
Processing an actual report leaves the remaining prospective effective values
unchanged.

\emph{Payoff accounting.} Work with adjusted costs, omitting accrued
direct payoffs. Absent selection reports contribute neither an offer
nor an excess. Whenever the rule inspects $k$ at $h'$, it has the
largest positive reservation gap. Replace $W_k$ by $S_k$ in the
static objective defining $\Pi_h(W)$. We show that this raises its
maximum by exactly $S_k-W_k$.

Write $\tau_k(h';w)$ for $k$'s replacement threshold when remaining
rivals are also available at values $w_\ell$. For finite
$\tau_k(h')$, Lemma~\ref{lem:joint-threshold-bound} gives
\begin{equation}
 0\leq\tau_k(h';w)-\tau_k(h')
 \leq\max\bigl(\{0\}\cup
       \{w_\ell-\tau_\ell(h'): \ell\ne k\}\bigr).
 \label{eq:joint-proof-threshold-bound}
\end{equation}
Since $W_\ell\leq z_\ell(h')$ and $k$ has the largest positive gap,
\eqref{eq:joint-proof-threshold-bound} gives
\begin{equation}
\begin{aligned}
 \tau_k(h';W)
 &\leq \tau_k(h')+\max\bigl(\{0\}\cup
       \{W_\ell-\tau_\ell(h'): \ell\ne k\}\bigr)\\
 &\leq \tau_k(h')+\bigl[z_k(h')-\tau_k(h')\bigr]
 =z_k(h').
\end{aligned}
\label{eq:joint-proof-leading-threshold}
\end{equation}
If $S_k>z_k(h')$, then $W_k=z_k(h')\geq\tau_k(h';W)$, so
some maximizing bundle contains $k$ at $W_k$.
Replacing $W_k$ by $S_k$ raises the maximum
by exactly $S_k-W_k$. Otherwise $W_k=S_k$ and nothing changes.

At stopping, $W_\ell\leq z_\ell(h')\leq\tau_\ell(h')$ for every
remaining $\ell$. GS then excludes any improvement from these
options, individually or together. If $A$ denotes the options
inspected after $h$, terminal selection payoff is consequently
$\Pi_h(W)+\sum_{k\in A}(S_k-W_k)$.
At each inspection, the reservation equation
\eqref{eq:joint-reservation} gives
\[
 \E_{h'}(S_k-W_k)+g_k(h')=\widetilde c_k.
\]
The expected selection excess and discovery benefit thus cover
the adjusted cost exactly. Taking iterated expectations over
inspections and restoring accrued direct payoffs gives
\eqref{eq:joint-local-value}. No independence between the
components of a report is used.

Finally, let $B\subseteq A$ be the newly inspected options eventually
selected. Replacing their values by their effective values in the terminal bundle
gives static payoff
\[
 \Pi_h(W)+\sum_{k\in A\setminus B}(S_k-W_k).
\]
This is at least $\Pi_h(W)$ and cannot exceed that maximum.
Thus it equals the maximum, proving the terminal-selection claim.
\end{proof}

These effective values are local to the starting history. They remain
consistent along each family's prospective sequence, but an arbitrary
inspection can change those sequences and require new effective values.
The lemma therefore does not assert the history-independent representation
considered in Appendix~\ref{app:fixed-representation-proofs}.

\paragraph{Cross-family boundary comparisons.}
\label{sec:joint-cross-boundaries}
Use the smaller-menu induction from
Section~\ref{sec:joint-why-rule}. For a step~3 comparison above all
outsiders, take $i,j$ in different families. For every
$0\leq x\leq g_i(h)$, forcing $j$ leaves $i$'s marginal
inspection benefit unchanged. At adjusted cost $x$, $i$ is
inspected next, since all outsiders remain in step~3. Hence
$r_{i\mid j}(x)=0$, and likewise in the reverse order. These provide
the zero-net-cost anchors for the boundary argument below.

If the selection term in $C_j(h,t)$ is zero, then
$S_j\leq\tau_j(h)+t$ whenever present. Its cutoff derivative
vanishes almost everywhere on that interval. In the reverse
comparison, the low-report argument in
Appendix~\ref{sec:joint-cross-omission} ensures that a deferred
positive-net-cost $i$ is eventually inspected for almost every $t$.
Its omission kernel
therefore vanishes as well. The same argument applies with $i,j$
exchanged, and if both selection terms vanish both weighted kernels
are zero. Integrating the common kernel from the anchors thus
also covers gaps that one or both options cannot attain.

If $j$ has an infinite threshold, it belongs to no finite-cost
residual bundle by Lemma~\ref{lem:joint-threshold-bound}. Its
selection report has no effect, and its discoveries affect only
its own family. A leading $i$ in another family is therefore
inspected next after $j$. At $j$'s cutoff $g_j(h)$, the reverse
order also inspects $j$ next, so both regrets are zero. If both
thresholds are infinite, both cutoffs are zero-net-cost cutoffs.
Common index levels in the numerical gap between steps~2 and~3
give these same cutoffs. Exact endpoints follow by continuity
of optimal values in costs.

\subsection{The symmetric-kernel test within a family}
\label{sec:joint-family-balance}

\begin{applemma}[Symmetric-kernel condition within a family]
\label{lem:joint-family-omission}
Under \eqref{eq:joint-payoff}, C1--C4, and gross-substitutes $-\rho$,
suppose the proposed rule is optimal in every smaller menu. Fix a
history, two remaining members $i,j$ of one family, and all outsider
inputs. At every common positive index level $u$ above every outsider's index,
\[
 r_{i\mid j}\bigl(C_i(h,u)\bigr)
 =r_{j\mid i}\bigl(C_j(h,u)\bigr),
\]
where the cutoffs refer to adjusted costs.
\end{applemma}

\begin{proof}
For two positive cutoff costs, their common index implies
\[
 a=\frac{g_i(h)-\widetilde c_i}{\alpha_i}
  =\frac{g_j(h)-\widetilde c_j}{\alpha_j}.
\]
In step~3, C3 and the common replacement threshold give
this equality from the reservation equation. In step~2 it
follows from their equal normalized surpluses. For $t\geq a$, put
\[
 \widetilde c_\ell(t)
 =\bigl[g_\ell(h)-\alpha_\ell t\bigr]^+,
 \qquad \ell=i,j.
\]
While both costs are positive, the options have the same index,
weakly above the initial level. At negative $t$, their common
reservation price rises with $t$. At nonnegative $t$, they have
normalized surplus $t$. Thus their index stays above every outsider's index.

\emph{Matched reports.}
We prove the matching for arbitrary $i,j$ and laminar topic groups,
using Figure~\ref{fig:family-topic-groups} only to illustrate the
argument. Its options $A,B$ play the roles of $i,j$, while $C$
illustrates a family member outside their smallest shared-topic group.
Match the forced options' selection reports and shared discoveries,
and use the same report for every outsider in both orders.

\emph{The deferred option keeps the family lead.}
If $A$ reports neither a selection value nor a shared discovery,
$B$ remains the leader and is inspected next. A discovery of $e_3$
affects neither $B$ nor $C$. The reverse order gives the same decision.
An $e_0$ discovery without $e_1$ leaves either deferred option ahead
of $C$, since their normalized marginal benefits fall equally.
A matched selection report changes the family's common threshold
identically, although an option in another family may move ahead.

\emph{Another family member moves ahead.}
An $e_1$ discovery by $A$ lowers $B$'s marginal benefit but not $C$'s,
so $C$ may overtake $B$. After the matched discovery by $B$, $C$
overtakes $A$ under the same conditions. If $C$ is then inspected,
its $e_0$ discovery lowers either deferred option's normalized gain
equally, while $e_2$ affects neither. Its selection report also changes
their thresholds identically. Thus $C$ preserves the comparison.

\emph{An option in another family moves ahead.}
An option such as $D,E,F$ has the same index in both orders.
Its discoveries affect neither $i$ nor $j$, and C1 gives the same
selection effect on their thresholds.

\emph{Arbitrary laminar groups.} For the arbitrary pair $i,j$, let $G$ be the smallest topic group
containing both, corresponding to $\{A,B\}$ in the figure.
The deferred option remains ahead within $G$, since shared discoveries
lower all members' normalized marginal benefits equally and unshared
discoveries lower only competitors' normalized marginal benefits in
subgroups excluding the deferred option. Thus only options
outside $G$ can intervene, as $C$ does. Their discoveries preserve
the comparison, since any of their topic groups that meets $G$
must contain all of $G$ by laminarity. Such discoveries lower its members'
normalized gains equally, while disjoint groups leave them unchanged.
The indices and reports of intervening options match in both
orders, and C1 gives identical effects on the deferred thresholds.

Induction over intervening inspections proves the matched inspection
or omission decisions for arbitrary $i,j$. An all-absent shared report
leaves the deferred option as the leader, so it is inspected next.

Let $p_{i\mid j}(t)$ be the probability that $i$ is omitted after $j$
at adjusted cost $\widetilde c_i(t)$. The smaller-menu induction makes
the proposed continuation optimal. Averaging the matched decisions
using C3 gives
\begin{equation}
 \alpha_i p_{i\mid j}(t)=\alpha_j p_{j\mid i}(t)
 \label{eq:family-weighted-omission}
\end{equation}
for almost every $t$ at which both costs are positive.

\emph{One positive cost.} Suppose
$g_i(h)/\alpha_i<t<g_j(h)/\alpha_j$. Option $i$ has zero adjusted
cost. After it is forced, consider any topic available to $j$ but not
$i$. Laminarity places its topic group inside every group shared
by the focal options. The preceding leader argument keeps $j$ ahead
of that topic's other reporters until $j$ is inspected. Only shared
topics can therefore lower $j$'s normalized gain beforehand. Their
total loss is at most $g_i(h)/\alpha_i<t$, leaving $j$ with positive
surplus. It is eventually inspected, so $p_{j\mid i}(t)=0$. The other
orientation is identical.

\emph{Integration.} Changing variables in
\eqref{eq:eventual-omission-envelope} along the affine costs yields
\[
 r_{i\mid j}(\widetilde c_i)
 =\alpha_i\int_a^{g_i(h)/\alpha_i}p_{i\mid j}(t)\,dt
 =\alpha_j\int_a^{g_j(h)/\alpha_j}p_{j\mid i}(t)\,dt
 =r_{j\mid i}(\widetilde c_j).
\]
Equation~\eqref{eq:family-weighted-omission} matches the common interval,
and the one-positive-cost argument makes any unmatched interval zero.
If an initial cutoff is already zero, the same one-sided argument
gives zero regret on the other side. Boundary levels follow by
continuity.

For completeness, the probability matching is needed only almost
everywhere. For any fixed presampled report profile there are finitely
many ordered histories. At each history, a deferred option's active
index increases strictly with $t$, so a tie with a fixed outsider
index or the stopping boundary occurs at most once. These finitely
many levels have measure zero. Tonelli's theorem gives the required
almost-everywhere matching even with atomic reports.
\end{proof}

\subsection{Deterministic family-specific cost growth}
\label{app:deterministic-costs}

\begin{proof}[Proof of Theorem~\ref{prop:deterministic-costs}]
Work with selection payoff less future net costs, subtracting accrued
inspection payoffs. Write $m_i(t)=\E(S_i-t)^+$ and
$\overline F_i(t)=\Pr(S_i>t)$.

\emph{Ordering one family.}
First suppose only one family $f$ remains uninspected, with arbitrary known
background options. Optimizing over those options leaves an additive
constant and a residual cost whose negative is GS by
Section~\ref{sec:joint-capping-step}. The family-interchangeability
assumption in Section~\ref{sec:deterministic-costs} makes that cost depend
only on the number selected: write it as $\rho_f(q)$, with $\rho_f(0)=0$.
Submodularity makes $\rho_f$ convex. A family with $\rho_f(1)=+\infty$ cannot
improve selection and is never inspected. Otherwise, when at least two
members remain, put $\ell=\rho_f(1)$ and $u=\rho_f(2)-\rho_f(1)\geq\ell$, allowing
$u=+\infty$. After a member reports $s$, the common replacement
threshold becomes
\[
 \tau_f(s)=\max\{0,s-\rho_f(1)\}-\max\{-\rho_f(1),s-\rho_f(2)\}
     =\max\{\ell,\min\{s,u\}\}.
\]

We prove by induction on the remaining family size that its first member
in the prescribed order, $i$, is optimal whenever inspection is
worthwhile. Stopping is optimal if $m_i(\ell)$ does not exceed the next
cost: GS makes thresholds nondecreasing, costs increase, and
$m_k\leq m_i$ for every remaining $k$. Thus every later inspection has
nonpositive conditional expected net gain. If the inequality reverses,
inspecting $i$ and stopping is profitable. This also proves the
one-option case.

For the induction step, compare $i$ with another first inspection $j$.
The two forced orders have the same total cost and continuation problem,
so $V_i-V_j=r_{j\mid i}-r_{i\mid j}$. Let $d$ be the cost of the
second inspection and set $L_k(t)=[d-m_k(t)]^+$. After $j$, induction
makes $i$ optimal if search continues. If stopping is optimal, forcing
$i$ cannot make a subsequent inspection profitable. Hence
\[
 r_{i\mid j}=\E L_i(\tau_f(S_j)),
 \qquad r_{j\mid i}\geq\E L_j(\tau_f(S_i)).
\]
For the second inequality, skipping $j$ lets the remaining options use
weakly earlier, cheaper inspection slots. With the future cost schedule
held fixed, adding a known option of value $s$ raises optimal
continuation payoff by at most its current selection gain
$(s-\tau)^+$. Indeed, mimic its optimal continuation policy without
that option. Lemma~\ref{lem:joint-threshold-bound} bounds its terminal
contribution by this current gain on every path. Comparing this skipping
policy with forcing $j$, and using nonnegative regret, gives the bound.

Let $z_k(d)$ solve $m_k(z_k(d))=d$. The layer-cake identity gives
\[
 \E L_i(\tau_f(S_j))
 =L_i(\ell)+\int_\ell^u
   \one_{\{t>z_i(d)\}}\overline F_i(t)\overline F_j(t)\,dt.
\]
Since $m_i\geq m_j$, we have $L_i\leq L_j$ and
$z_i(d)\geq z_j(d)$. The common integrand therefore implies
$r_{i\mid j}\leq r_{j\mid i}$, completing the induction. The stated
tie convention makes the rule follow this family order.

\emph{Attainment of the static value.}
At any starting history and submenu, give each remaining option the
fixed auxiliary inspection cost assigned to its family position in
\eqref{eq:deterministic-prospective-values}. These auxiliary costs rise
along the family order, while the functions $m_i$ fall, so the resulting
reservation prices are nonincreasing along that order. By family
interchangeability and the tie convention, the auxiliary pure-bundle rule
inspects only family
prefixes. Its family leaders have exactly the same current costs,
reservation prices, and replacement thresholds as in the original
count-cost problem. Coupling reports therefore gives identical
inspection and selection decisions. Theorem~\ref{thm:effective-value-selection}
shows that this policy attains
$\widehat V(h)=\E_h\Pi_h(W)$ and selects a maximizing bundle in
\eqref{eq:deterministic-static-value}. Here the reservation prices are reconstructed
from the history and remaining menu when defining $\widehat V$ off the rule's
path. Together with the preceding induction, this also identifies
$\widehat V$ as the optimal value in every one-family problem with known
background options.

\emph{Optimality across families.}
For any proposed inspection $j$ in family $f$, condition on all
prospective effective values outside $f$. These values are independent of the
reports in $f$, and the corresponding deterministic reservation prices are unchanged by inspecting $j$.
Treat these outside values as known selection opportunities. Optimizing
over them and the already inspected options leaves a symmetric GS
residual cost for $f$. The one-family result and its Bellman inequality
therefore apply to every choice of $j$. Integrating over the outside
values gives
\[
 \widehat V(h)\geq-\kappa_j(h)+\E_h\widehat V(h_j).
\]
Also, $\widehat V(h)$ weakly exceeds stopping payoff in the net-cost formulation,
by selecting no remaining offers in the static problem. Finite-horizon
backward induction consequently bounds every policy by $\widehat V$. The
deterministic-cost rule attains this bound by the auxiliary
construction, so it is optimal. The argument starts at any history and
submenu, with the surviving family order and current inspection counts.
This proves optimality and the static representation in the net-cost
formulation.
\end{proof}

\section{Gross substitutes and indexability}
\label{app:deterministic-gs}\label{sec:deterministic-gs}

\citet{FujishigeYang2003} showed that gross substitutes is equivalent
to $\Mnat$-concavity in discrete convex analysis
\citep{MurotaShioura1999,Murota2003}.
Equivalently, a finite valuation satisfies GS if and only if
it is submodular and satisfies the local exchange condition
\citep{ReijnierseVanGellekomPotters2002,Murota2021}.
The latter requires, for every $B\subseteq\cO$ and distinct
$i,j,k\notin B$,
\begin{equation}
\begin{aligned}
v(B\cup\{i,j\})+v(B\cup\{k\})
\leq \max\bigl\{&
v(B\cup\{i,k\})+v(B\cup\{j\}),\\
&
v(B\cup\{j,k\})+v(B\cup\{i\})
\bigr\}.
\end{aligned}
 \label{eq:gs-local-exchange}
\end{equation}

The \(\Mnat\)-exchange form of gross substitutes requires that for all
\(A,B\subseteq\cO\) and every \(i\in A\setminus B\), either
\begin{equation}
 v(A)+v(B)
 \leq
v(A\setminus\{i\})+ v(B\cup\{i\}),
 \label{eq:mnat-transfer}
\end{equation}
or there is \(j\in B\setminus A\) such that
\begin{equation}
 v(A)+v(B)
 \leq
 v\bigl((A\setminus\{i\})\cup\{j\}\bigr)
 +v\bigl((B\setminus\{j\})\cup\{i\}\bigr).
 \label{eq:mnat-swap}
\end{equation}

\begin{proof}[Proof of Theorem~\ref{thm:deterministic-gs-necessity}]
Fix a compatible report profile $y=(y_i)_{i\in\cO}$ for which the
induced valuation $U_y$ in \eqref{eq:deterministic-residual} is
nondecreasing. For $B\subseteq\cO$, define
\[
 U_y^B(A)=U_y(B\cup A)-U_y(B),
 \qquad A\subseteq\cO\setminus B.
\]
Once the reports in $B$ have been observed, inspecting $A$ yields
$U_y^B(A)-\sum_{\ell\in A}c_\ell$.
Monotonicity gives $U_y^B(\{\ell\})\geq0$ for every remaining $\ell$.

\emph{Submodularity.}
Fix $B\subseteq\cO$ and distinct $i,j\notin B$. Suppose
$U_y^B(\{i,j\})>U_y^B(\{i\})+U_y^B(\{j\})$.
Choose $c_i>U_y^B(\{i\})$ and $c_j>U_y^B(\{j\})$ sufficiently close
to these gains that $U_y^B(\{i,j\})>c_i+c_j$.
Both singleton menus uniquely stop, but inspecting both
options is profitable. Since removing an unopened option
does not change the other's index, the fixed tie-break order
requires stopping in the pair as well, a contradiction.
Since $B,i,j$ were arbitrary, $U_y$ is submodular.

\emph{The local exchange condition.}
Fix $B\subseteq\cO$ and distinct $i,j,k\notin B$ at which
\eqref{eq:gs-local-exchange} fails. Write
\[
\delta_{\ell r}=U_y^B(\{\ell\})+U_y^B(\{r\})-U_y^B(\{\ell,r\})\geq0
\]
for the loss in joint gains relative to inspecting each
option alone. The failed exchange condition gives
$\delta_{ij}<\min\{\delta_{ik},\delta_{jk}\}$.
Choose costs $(c_i,c_j,c_k)$ so that
\[
\begin{gathered}
\delta_{ij}
<U_y^B(\{i\})-c_i=U_y^B(\{j\})-c_j
<U_y^B(\{k\})-c_k\\
<\min\{\delta_{ik},\delta_{jk},
U_y^B(\{i,j\})-c_i-c_j\}.
\end{gathered}
\]
These inequalities are feasible because
$\delta_{ij}<\min\{\delta_{ik},\delta_{jk}\}$ and so we can choose $c_i$ and $c_j$ so that $\delta_{ij}
<U_y^B(\{i\})-c_i=U_y^B(\{j\})-c_j< \min\{\delta_{ik},\delta_{jk}\}$. 
Adding $U_y^B(\{i,j\})-c_i-c_j$ to the min operator preserves these inequalities because   $U_y^B(\{i,j\})-c_i-c_j
=2(U_y^B(\{i\})-c_i)-\delta_{ij}>U_y^B(\{i\})-c_i$.
Finally we choose $c_k$ so that the second and third inequalities hold.
These costs are positive, since monotonicity implies
$\delta_{\ell r}\leq\min\{U_y^B(\{\ell\}),U_y^B(\{r\})\}$.

In $\{i,k\}$, inspecting $k$ alone is profitable and better
than inspecting $i$ alone. Inspecting both adds only
$U_y^B(\{i\})-c_i-\delta_{ik}<0$ to the payoff from $k$.
Thus inspecting only $k$ is uniquely optimal.
The same holds in $\{j,k\}$, so unchanged indices and the
fixed tie-break order require $k$ first in the triple.

But the chosen costs make inspecting $\{i,j\}$ better than
inspecting $k$ alone, hence better than the empty set, every
singleton, and either pair containing $k$.
Adding $k$ to $\{i,j\}$ is also unprofitable, since
submodularity gives
\[
U_y^B(\{i,j,k\})-U_y^B(\{i,j\})-c_k
\leq U_y^B(\{i,k\})-U_y^B(\{i\})-c_k
=U_y^B(\{k\})-c_k-\delta_{ik}<0.
\]
Thus $\{i,j\}$ is the unique optimal inspected set in the
triple. Any policy starting with $k$ must inspect a set
containing $k$, so it is strictly suboptimal, a contradiction.

Hence \eqref{eq:gs-local-exchange} holds for every $B,i,j,k$.
Together with submodularity, it implies GS by
\citet[Theorem~10]{ReijnierseVanGellekomPotters2002}.
\end{proof}

\subsection{Proof of Corollary~\ref{cor:joint-index-existence}}
\label{sec:joint-neutral-necessity}

\begin{proof}
For necessity, suppose an index rule is uniformly optimal
on this comparison class. Give every option deterministic
selection value $L>0$ and no direct inspection payoffs or overlapping inspection benefits.
These profiles satisfy C3, and C4 is vacuous because no topic is
reported. After inspecting $A$, stopping pays
$\max_{B\subseteq A}\{L|B|-\rho(B)\}$.
This payoff is nondecreasing in $A$, since enlarging $A$ expands
the available selections. The deterministic menu comparisons in
the proof of Theorem~\ref{thm:deterministic-gs-necessity} therefore
require it to satisfy gross substitutes.
Subtracting $L|A|$ preserves the exchange inequalities
\eqref{eq:mnat-transfer}--\eqref{eq:mnat-swap}, since both
sides have the same total cardinality. Moreover,
\[
\begin{aligned}
&\max_{B\subseteq A}\{L|B|-\rho(B)\}-L|A|\\
&\qquad=\max_{B\subseteq A}\{-\rho(B)-L|A\setminus B|\}
\xrightarrow[L\to+\infty]{}-\rho(A).
\end{aligned}
\]
Since there are finitely many bundles, the exchange conditions
\eqref{eq:mnat-transfer}--\eqref{eq:mnat-swap} remain valid
as $L\to+\infty$. Thus $-\rho$ satisfies gross substitutes,
which is therefore necessary for a uniformly optimal index.
Theorem~\ref{thm:joint-optimality} supplies the converse.

For continuation from $h_0$, apply the same deterministic-report
argument to the reduced problem with bundle cost $\rho_{h_0}$.
Corollary~\ref{cor:joint-continuation} supplies the converse.
\end{proof}

%\clearpage
%\section*{Online Supplement}
%\addcontentsline{toc}{section}{Online Supplement}

\section{Supporting results for the payoff representation}
\label{app:joint-identification}
This appendix proves the stronger selection-payoff characterization
used in Theorem~\ref{thm:joint-representation}. It permits a fixed
overlapping-inspection-benefit component and shared reports, then
establishes the bundle-cost recovery lemma and completes the proof.

We keep the reporting technology and topic payoffs fixed. We assume
direct inspection payoffs may be varied while holding the other report
components fixed, and that changing a report's direct payoff from zero
to $d$ changes the stopping payoff by exactly $d$. Thus the exercise
identifies the selection payoff. It does not characterize preferences
over the overlapping inspection benefits. Finally, we assume a
permitted threshold uses only observed reports and fixed technology and
is common to unopened family members.

With a deterministic report, the largest inspection cost worth paying reveals
what that report adds to payoff. To utilize this idea for identification, we require C4
throughout the full class of report distributions determined by the reporting
technology and C3, including every compatible deterministic report. Consequently, for every
topic $e$, permitted pool $P$, and permitted prizes $x,x'$, 
\[
 \Phi_e(P\cup\{x,x'\})-\Phi_e(P\cup\{x'\})
 \leq \Phi_e(P\cup\{x\})-\Phi_e(P).
\]
Thus each fixed prize adds weakly less value as the pool grows, a
stronger requirement than Theorem~\ref{thm:joint-optimality} needs.
%Other family members can be given matching known reports, so C3 also holds and these one-option comparisons lie in the full class of report distributions.

\begin{theorem}[Extended selection-payoff characterization]
\label{thm:joint-representation-extended}
Maintain C2--C3 and suppose C4 holds throughout the full class of report
distributions. The generalized rule is uniformly optimal on this class
for some permitted thresholds if and only if
\begin{equation}
 U(h) = \sum_{i\in \cI(h)}D_i + \Phi(h)
 + \max_{B\subseteq \cI_S(h)}\{S(B)-\rho(B)\}
 \label{eq:derived-bundle-representation}
\end{equation}
for a fixed table $\rho$ satisfying C1 and such that $-\rho$
is gross substitutes. The bundle-cost table, $\rho$, and its replacement thresholds, $\tau_i$, are unique.
\end{theorem}

\paragraph{Proof sketch.}
Suppose the rule is uniformly optimal. At an admitted history $h$, offer only $i$ with deterministic report
$y=(0,s,x)$, first setting the additive direct inspection payoff
to zero so that the rule's cutoff is nonnegative. The optimal inspection decision compares
cost with the actual payoff gain
$U(h\oplus(i,y))-U(h)$. The generalized rule instead uses the cutoff
$\Phi(h\oplus(i,y))-\Phi(h)+(s-\tau_i(h))^+$.
Uniform optimality therefore requires the actual payoff gain to equal
the rule's cutoff: otherwise, the rule would choose a strictly worse
action at some nonnegative inspection cost.
By the maintained additivity of direct inspection payoffs, changing
the direct payoff from zero to $d$ adds $d$ to this gain. Hence, for
every deterministic report $y=(d,s,x)$,
\begin{equation}
 U(h\oplus(i,y))-U(h)
 =d+\Phi(h\oplus(i,y))-\Phi(h)+(s-\tau_i(h))^+.
 \label{eq:joint-insertion-hinge}
\end{equation}
Thus direct inspection payoffs and marginal benefits enter additively, while a
selection value adds nothing below $\tau_i(h)$ and only its excess
above that threshold otherwise. An absent selection report contributes
zero to the last term. This identifies the functional form of the
payoff gain from every report. Appendix~\ref{sec:joint-representation-proof}
recovers the unique bundle-cost representation from these gains and
establishes C1, gross substitutes, and the converse.

\subsection{Recovering the bundle-cost representation}
\label{app:hinge-integration-proof}

The following lemma recovers the bundle-cost table from the payoff remaining after subtracting direct inspection payoffs and overlapping inspection benefits.

\begin{applemma}[Recovering the bundle-cost representation]
\label{lem:hinge-integration}
Let $\cO$ be finite and let
$\{\widetilde U_{J}:\R^{J}\to\R\}_{J\subseteq\cO}$
be set-indexed, with $\widetilde U_\varnothing=0$.
Suppose that for every $J\subseteq\cO$, every $i\notin J$,
and every $s_{J}$, there is
$\tau_i^{J}(s_{J})\in\R\cup\{+\infty\}$ such that
\begin{equation}
 \widetilde U_{J\cup\{i\}}(s_{J},s)-\widetilde U_{J}(s_{J})
 =(s-\tau_i^{J}(s_{J}))^+
 \qquad\text{for every }s\in\R.
 \label{eq:hinge-system}
\end{equation}
Then there is a unique bundle-cost table
$\rho:2^{\cO}\to\R\cup\{+\infty\}$,
with $\rho(\varnothing)=0$, such that
\begin{equation}
 \widetilde U_{J}(s_{J})=\max_{B\subseteq J}\{s(B)-\rho(B)\}
 \qquad\text{for every }J\subseteq\cO.
 \label{eq:joint-integrated-selection}
\end{equation}
The bundle costs are
\begin{equation}
 \rho(B)=\lim_{t_i\to+\infty,\ i\in B}
       \left[\sum_{i\in B}t_i-\widetilde U_B(t_B)\right].
 \label{eq:joint-bundle-coefficient}
\end{equation}
The thresholds coincide with the replacement thresholds in
\eqref{eq:joint-threshold-definition}.
\end{applemma}

\begin{proof}
We define $\rho$ by \eqref{eq:joint-bundle-coefficient}, then
recover the payoff by separating inclusion from exclusion.
 Fix $B$ and $i\in B$. Applying \eqref{eq:hinge-system}
with $J=B\setminus\{i\}$ and $s=t_i$ shows that
increasing $t_i$ raises $\widetilde U_B(t_B)$ by at
most the same amount. Thus the expression defining
$\rho(B)$ is nondecreasing in each $t_i$, so its
limit exists in $\R\cup\{+\infty\}$. For
$B=\varnothing$, \eqref{eq:joint-bundle-coefficient}
gives $\rho(\varnothing)=-\widetilde U_\varnothing=0$.

Applying \eqref{eq:hinge-system} with $s=t$ and letting
$t\to+\infty$ gives
\begin{equation}
\lim_{t\to+\infty}
[\widetilde U_{J\cup\{i\}}(s_{J},t)-t]
=\widetilde U_{J}(s_{J})-\tau_i^{J}(s_{J}).
\label{eq:joint-threshold-limit}
\end{equation}
The right side is $-\infty$ when $\tau_i^{J}(s_{J})=+\infty$.
Substituting this identity into \eqref{eq:hinge-system} gives
\begin{equation}
\widetilde U_{J\cup\{i\}}(s_{J},s)
=\max\left\{
\widetilde U_{J}(s_{J}),
s+\lim_{t\to+\infty}
[\widetilde U_{J\cup\{i\}}(s_{J},t)-t]
\right\}.
\label{eq:joint-include-exclude}
\end{equation}
The two terms correspond to excluding and including $i$.

Apply \eqref{eq:joint-include-exclude} successively to
each option. Each application splits every term into two. After applying the identity to every option, the resulting maximum has one term for each \(B\subseteq J\), obtained by taking the second term of \eqref{eq:joint-include-exclude} for options in \(B\) and the first for all others.
Each bracketed expression is nonincreasing in every $t_i$
sent to infinity, so the limits commute with one another
and with finite maxima. Thus
\[
\begin{aligned}
\widetilde U_{J}(s_{J})
&=\max_{B\subseteq J}\left\{
s(B)+\lim_{t_i\to+\infty,\ i\in B}
\left[\widetilde U_B(t_B)-\sum_{i\in B}t_i\right]
\right\}=\max_{B\subseteq J}\{s(B)-\rho(B)\},
\end{aligned}
\]
where the second equality uses
\eqref{eq:joint-bundle-coefficient}.

To prove uniqueness, rewrite 
\eqref{eq:joint-integrated-selection} as a cost-minimization problem
\[
 \sum_{i\in B}t_i-\widetilde U_B(t_B)
 =
 \min_{C\subseteq B}
 \left\{\rho(C)+\sum_{i\in B\setminus C}t_i\right\}.
\]
For $C=B$, the expression inside braces is $\rho(B)$.
For $C\ne B$, at least one $t_i$ remains in the sum and goes to infinity as we take the limit $t_i\to+\infty$ for all $i\in B$. Therefore, at the limit, the minimum converges to $\rho(B)$, leading to \eqref{eq:joint-bundle-coefficient},
proving uniqueness.

Finally, by \eqref{eq:joint-integrated-selection},
the limit in \eqref{eq:joint-threshold-limit} equals
the second maximum in \eqref{eq:joint-threshold-definition},
while $\widetilde U_{J}(s_{J})$ equals the first.
Thus $\tau_i^{J}(s_{J})$ is the replacement threshold.
\end{proof}

\subsection{Proof of Theorem~\ref{thm:joint-representation-extended}}
\label{sec:joint-representation-proof}

\begin{proof}
Suppose the generalized rule is uniformly optimal. The known-report
comparisons in the proof sketch above establish
\eqref{eq:joint-insertion-hinge} at every admitted history. We recover
the payoff representation from that identity.

\emph{Removing direct inspection payoff and discovery coordinates.}
Subtract their payoffs and write
\[
 \widetilde U(h)=U(h)-\sum_{k\in \cI(h)}D_k-\Phi(h).
\]
For a report $y=(d,s,x)$ with a selection value, the payoff-gain
identity gives
\[
 \widetilde U(h\oplus(i,y))-\widetilde U(h)
 =(s-\tau_i(h))^+.
\]
The change is zero when the selection report is absent.

Fix all observed reports except that of $i$. Compare two reports
$y=(d,s,x)$ and $y'=(d',s,x')$ from $i$ with the same selection
value. Order invariance allows $i$ to be inspected last in both
histories. Write $h_0$ for their common history before that inspection.
The displayed formula gives
\[
 \widetilde U(h_0\oplus(i,y))
 =\widetilde U(h_0)+(s-\tau_i(h_0))^+
 =\widetilde U(h_0\oplus(i,y')).
\]
Both the preceding payoff and the threshold are unchanged because
$h_0$ is the same. Thus changing $i$'s direct inspection payoff or discoveries
cannot change the final residual payoff. Applying this comparison to
each inspected option removes dependence on all those coordinates.
If an option has no selection report, place it last instead. Its
residual payoff change is zero, so deleting that inspection also
leaves the residual payoff unchanged.

Consequently, $\widetilde U(h)$ depends only on
$J=\cI_S(h)$ and the selection values $s_{J}$. Denote this function by
$\widetilde U_{J}(s_{J})$. At the empty history, $U=0$, there are no
direct inspection payoffs, and every topic pool has payoff zero. Hence
$\widetilde U_\varnothing=0$.

\emph{Recovering the thresholds and bundle costs.}
For any remaining $i$ and any selection value $s$, we have
\[
 \widetilde U_{J\cup\{i\}}(s_{J},s)-\widetilde U_{J}(s_{J})
 =(s-\tau_i(h))^+.
\]
The left side depends only on $J,s_{J}$, and $s$. As a function of $s$,
it uniquely determines $\tau_i(h)$ as the cutoff above which the
change is positive, with cutoff $+\infty$ if the change is always
zero. Thus histories with the same observed selection identities and
values give the same threshold for $i$. These are precisely the
hypotheses of Lemma~\ref{lem:hinge-integration}. It gives a unique
fixed table $\rho$, with $\rho(\varnothing)=0$, such that
\[
 \widetilde U_{J}(s_{J})=\max_{B\subseteq J}\{s(B)-\rho(B)\},
\]
and identifies the proposed $\tau_i$ with its replacement thresholds.
Adding back direct inspection payoffs and overlapping inspection benefits proves
\eqref{eq:derived-bundle-representation}.

\emph{C1.}
Let $i,j$ be members of the same family and fix a set $J$ of inspected options with selection values,
containing neither. Their thresholds at a common preceding
history are equal. Hence, for every $s_{J}$ and $s$,
\[
 \widetilde U_{J\cup\{i\}}(s_{J},s)
 =\widetilde U_{J}(s_{J})+(s-\tau_i(h))^+
 =\widetilde U_{J\cup\{j\}}(s_{J},s).
\]
To recover the costs of these two bundles, let all their selection
values tend to $+\infty$ as in
\eqref{eq:joint-bundle-coefficient}. The total selection values
and residual payoffs agree under the replacement of $i$ by $j$,
so their differences have the same limit. Therefore
$\rho(J\cup\{i\})=\rho(J\cup\{j\})$.
Any permutation within a family is a sequence of such exchanges,
so $\rho$ satisfies C1.

\emph{Gross substitutes and the converse.}
We have obtained \eqref{eq:joint-payoff} and C1. Uniform optimality on
the full class of report distributions implies uniform optimality on the comparison
class of Corollary~\ref{cor:joint-index-existence}. That corollary
therefore requires $-\rho$ to satisfy gross substitutes.
Conversely, for a payoff of the stated form, C1 holds and every profile
in the full class of report distributions satisfies C3--C4. Applying
Theorem~\ref{thm:joint-optimality} to each profile proves uniform
optimality. Uniqueness of the table and its replacement thresholds
follows from Lemma~\ref{lem:hinge-integration}.
\end{proof}

\section{Effective values without overlapping inspection benefits}
\label{app:scalar-benchmark}

\begin{proof}[Proof of Theorem~\ref{thm:effective-value-selection}]
We use the effective-value accounting developed by
\citet{KleinbergWaggonerWeyl2016} and \citet{Armstrong2017},
and extended to bundles by \citet{Singla2018}.

First inspect the options with $c_i\leq\E D_i$. The cost adjustment
in Appendix~\ref{sec:joint-preliminaries} justifies this step. Their
selection values enter unchanged, and their expected direct inspection payoff
surpluses are retained separately. Every such option is inspected,
so the sum of these expected surpluses is
$\sum_{i\in \cR}(\E D_i-c_i)^+$.

For the remaining options, adjusted costs are positive and marginal
benefits are zero. Lemma~\ref{lem:joint-local-value} applies. Its
prospective reservation prices are now fixed, so
$W_i=\min\{S_i,z_i\}$, independently of the prospective
family sequences. Conditional on the initially inspected reports,
the lemma gives both the expected payoff and the maximizing terminal
selection. Taking expectations over those reports yields
\eqref{eq:effective-choice-value}, since their values were used unchanged
from the outset. Theorem~\ref{thm:joint-optimality} makes the evaluated
rule optimal.

The same argument applies after any admitted history. Without
overlapping inspection benefits, the remaining reservation prices and surplus
assignments do not change, establishing the history-independent
interpretation and the terminal-selection claim.

For continuation from $h_0$, apply the result to the reduction in
Corollary~\ref{cor:joint-continuation}. Substituting
\eqref{eq:joint-initial-residual-cost} cancels the initial constant,
giving both conclusions at every continuation history and submenu
with the same effective values and surpluses.
\end{proof}

\section{Limits of history-independent effective values}
\label{app:fixed-representation-proofs}

With overlapping inspection benefits, an index rule can remain
optimal even when no history-independent effective-value representation
exists. The reason is that an inspection may be worthwhile for its overlapping benefit now
but offer little once other inspections have provided the same benefits.

Consider the payoff in \eqref{eq:joint-payoff} and assume every
report supplies a selection value. Retain the notation of
Section~\ref{sec:scalar-choice-main}, but leave the assignment formulas
unspecified. Let $W_i$ be option $i$'s assigned value for selection
and $q_i$ its assigned surplus outside selection. We allow arbitrary
integrable assignments $W_i(Y)\leq S_i$ and $q_i(Y)$, where $Y$ is
the entire presampled report profile. Thus $W_i$ need not equal $\min\{S_i,z_i\}$, and $q_i$ may be signed. Both assignments
may also depend on all fixed primitives. A \emph{history-independent
effective-value representation} uses these same functions at every
admitted inspection history to express continuation payoff as
\begin{equation}
 V(h,\cR)=\sum_{i\in \cI}D_i+\Phi(h)
 +\E_h\left[
 \max_{C\subseteq \cI,\ B\subseteq \cR}
 \{S(C)+\sum_{i\in B}W_i-\rho(C\cup B)\}
 +\sum_{i\in \cR}q_i
 \right].
 \label{eq:fixed-value-representation}
\end{equation}
As reports arrive, the conditional expectations of $W_i$ and $q_i$
change, but the assignment functions do not.

To compare inspecting $k$ now with leaving it until last, let
$h_k^{\mathrm{last}}$ be the random history obtained from $h$ by
inspecting every other remaining option in a fixed order. Recall the
gross one-inspection gain $\mu_k(h)\equiv\E_h[U(h_k)-U(h)]$ from
Assumption~\ref{sec:environment-depletion}.
Equation~\eqref{eq:joint-one-inspection-gain} gives
\[
 \mu_k(h)=\E D_k+g_k(h)
 +\E_h(S_k-\tau_k(h))^+.
\]
Thus $\mu_k(h)-c_k$ is the expected net gain from inspecting $k$ and
then stopping. At $h_k^{\mathrm{last}}$, only $k$ remains, so the
optimal gain over stopping is
$(\mu_k(h_k^{\mathrm{last}})-c_k)^+$.

\begin{theorem}[A test for nonexistence of history-independent representations]
\label{thm:fixed-representation-necessity}
A history-independent representation requires, at every history $h$
and remaining option $k$,
\begin{equation}
 \E D_k + g_k(h) -c_k
 \leq
 \E_h\left[
 \bigl(\mu_k(h_k^{\mathrm{last}})-c_k\bigr)^+
 \right].
 \label{eq:fixed-representation-condition}
\end{equation}
A violation at any history and option  rules out every
representation of the form \eqref{eq:fixed-value-representation}.
\end{theorem}
 
The theorem asks whether one surplus assignment can account for an
option's value both now and after all other inspections. Inspecting
$k$ now generates direct and overlapping inspection payoffs even if
$k$ is not selected. Their expected net return must be covered by
$\E_hq_k$, since replacing $W_k$ by $S_k$ cannot reduce the static
selection payoff. When $k$ is last, its expected assigned surplus
cannot exceed the total gain from deciding whether to inspect it.
Although other reports can change the conditional expectation of
$q_k$, averaging over those reports returns the same $\E_hq_k$.
These two requirements give \eqref{eq:fixed-representation-condition}.
If $g_k(h)+\E D_k>c_k$ but $\mu_k(h_k^{\mathrm{last}})\leq c_k$
almost surely, \eqref{eq:fixed-representation-condition} fails.

\begin{corollary}[Nonexistence of history-independent representations]
\label{cor:fixed-representation-nonexistence}
Under the assumptions of Theorem~\ref{thm:joint-optimality}, suppose every
report supplies a selection value and, for some admitted history $h$
and remaining option $k$,
\[
 g_k(h)>\E_h g_k(h_k^{\mathrm{last}}).
\]
Scale each topic payoff to $\lambda\Phi_e$ for $\lambda>0$, keeping all
other primitives fixed. For all sufficiently large $\lambda$, no
history-independent representation of the form
\eqref{eq:fixed-value-representation} exists, even when the assignments
may depend on $\lambda$.  
\end{corollary}

The corollary's condition means that other inspections reduce $k$'s
overlapping benefit on average, for example by revealing a fact that
$k$ could also reveal. Scaling these benefits magnifies the loss from
waiting, while keeping selection values, direct inspection payoffs,
and inspection costs fixed. Eventually the two bounds in
Theorem~\ref{thm:fixed-representation-necessity} become incompatible.
The generalized rule accounts for this depletion by updating its
indices after each report, and positive scaling preserves the
assumptions for its optimality.
This nonexistence result concerns representations of the form
\eqref{eq:fixed-value-representation}, not all effective-value
bounds or arguments.

\begin{proof}[Proof of Theorem~\ref{thm:fixed-representation-necessity}]
Inspecting $k$ next and then continuing optimally is feasible, so
$V(h,\cR)\geq-c_k+\E_hV(h_k,\cR\setminus\{k\})$. Compare \eqref{eq:fixed-value-representation}
before and after this inspection. Once $k$ is inspected, its assigned
surplus $q_k$ disappears from the sum over remaining options. Its direct inspection payoff
$D_k$ and marginal benefit $\Phi(h_k)-\Phi(h)$ enter the realized payoff,
while $S_k$ replaces $W_k$ in selection. This replacement cannot lower
the selection maximum because $S_k\geq W_k$. All other assignments
remain fixed since the representation is history-independent, so averaging over $k$'s report leaves their expected
surpluses unchanged. Hence,
\[
 -c_k+\E_hV(h_k,\cR\setminus\{k\})
 \geq V(h,\cR)+\E D_k+g_k(h)-c_k-\E_hq_k.
\]
Together, the two inequalities give
$\E_hq_k\geq g_k(h)+\E D_k-c_k$.

At $h_k^{\mathrm{last}}$,  the representation expresses the optimal gain over stopping, $(\mu_k(h_k^{\mathrm{last}})-c_k)^+$, as
$\E_{h_k^{\mathrm{last}}}q_k$ plus the expected selection gain from
offering $k$ at $W_k$. That selection gain is nonnegative since
the best bundle of inspected options remains available. Hence
$\E_{h_k^{\mathrm{last}}}q_k
\leq(\mu_k(h_k^{\mathrm{last}})-c_k)^+$.

The same $q_k(Y)$ is used at both histories, so iterated expectation
gives $\E_h[\E_{h_k^{\mathrm{last}}}q_k]=\E_hq_k$.
Combining the bounds yields
\begin{equation*}
 g_k(h)+\E D_k-c_k
 \leq \E_hq_k
 \leq
 \E_h\left[
 \bigl(\mu_k(h_k^{\mathrm{last}})-c_k\bigr)^+
 \right],
\end{equation*}
which proves \eqref{eq:fixed-representation-condition}.
\end{proof}

\begin{proof}[Proof of Corollary~\ref{cor:fixed-representation-nonexistence}]
Continue to write $g_k$ for the unscaled
marginal benefit. By \eqref{eq:joint-leader-bound}, $k$'s replacement
threshold when it is last is at least $\tau_k(h)$. Its expected
selection gain is therefore at most $\E_h(S_k-\tau_k(h))^+$.
Since marginal benefits are nonnegative, the inequality
$(x+y)^+\leq x+y^+$ for $x\geq0$ bounds the expected continuation
gain when $k$ is last by
\[
 \lambda\E_h g_k(h_k^{\mathrm{last}})
 +\left(\E_h(S_k-\tau_k(h))^++\E D_k-c_k\right)^+.
\]
A history-independent representation would therefore require, by
Theorem~\ref{thm:fixed-representation-necessity},
\[
 \lambda\left[g_k(h)-\E_h g_k(h_k^{\mathrm{last}})\right]
 \leq
 \max\left\{c_k-\E D_k,\E_h(S_k-\tau_k(h))^+\right\}.
\]
The strict inequality in the corollary makes the left side grow without
bound as $\lambda$ increases, while the right side remains finite and
unchanged. Thus the necessary condition fails for all sufficiently large
$\lambda$. Since positive scaling preserves C4's declining gains and all
other assumptions, the generalized rule remains optimal at every scale.
\end{proof}

\end{document}